\documentclass[twocolumn]{aastex701}

\usepackage{amsmath}

\newcommand{\vic}[1]{\textsf{#1}}  % visual-inspection class names (BAL / narrow / none)
\newcommand{\tcell}[2]{\parbox[t]{#1}{\raggedright #2\strut}}  % ragged-right table cell of fixed width; p{} columns break aastex701 with array.sty v2.6
\defcitealias{VASWANI2017}{V17}

\begin{document}

\title{Self-Supervised Contrastive Learning of DESI Quasar Spectra}

\author[orcid=0009-0000-7532-5473]{Anning Gao}
\altaffiliation{These authors contributed equally to this work.}
\affiliation{Department of Astronomy, The Ohio State University, Columbus, OH 43210, USA}
\affiliation{Center for Cosmology and AstroParticle Physics (CCAPP), The Ohio State University, Columbus, OH 43210, USA}
\email[show]{gao.2526@osu.edu}

\author[orcid=0000-0002-8246-7792]{Zechang Sun}
\altaffiliation{These authors contributed equally to this work.}
\affiliation{Department of Astronomy, Tsinghua University, Beijing 100084, People's Republic of China}
\email{szc22@mails.tsinghua.edu.cn}

\author[orcid=0000-0001-5082-9536]{Yuan-Sen Ting}
\affiliation{Department of Astronomy, The Ohio State University, Columbus, OH 43210, USA}
\affiliation{Center for Cosmology and AstroParticle Physics (CCAPP), The Ohio State University, Columbus, OH 43210, USA}
\affiliation{Max-Planck-Institut f\"{u}r Astronomie, K\"{o}nigstuhl 17, D-69117 Heidelberg, Germany}
\affiliation{Asia School of Business, No. 1 \& 11, Jalan Dato Onn, 50480 Kuala Lumpur, Malaysia}
\email{ting.74@osu.edu}

\begin{abstract}

Surveys now produce millions of quasar spectra, but most machine-learning tools for them are trained for one task on many labels. We present the REstframe SPECtral Transformer (RESPECT), an encoder trained with a contrastive objective on 1,443,974 quasar spectra from Data Release 1 of the Dark Energy Spectroscopic Instrument (DESI). We apply it to tasks with different label requirements, such as searches for rare objects and catalog contaminants, the classification of broad absorption line (BAL) quasars, and the detection of redshift errors. Without labels, its embedding retrieves similar spectra, and outliers at fixed redshift reveal rare quasars and catalog contaminants. For BAL quasars, pretraining reduces the labels needed for an area under the receiver operating characteristic curve of 0.90 by factors of 6.4 with fine-tuning and 3.3 with the frozen embedding. A classifier fine-tuned on 1,450 visually inspected spectra assigns 18.4\% of the quasars to the BAL class, between the 7.0\% and 28.1\% from the balnicity and absorption indices of DESI, respectively. Without labeled redshift errors, an estimator on the embedding predicts redshift offsets for 581,890 spectra with a scatter of 173~km~s$^{-1}$ on trusted redshifts. Blind inspection confirms 71\% of its large-redshift-offset flags at $z\geq1.5$, where an estimated 4\% of the catalog redshifts are wrong by more than 1,000~km~s$^{-1}$, compared with 4.5\%--12.2\% in DESI survey validation. The encoder attends to broad spectral features and neglects narrow ones. We release the BAL class probabilities and the redshift offsets, and discuss the limitations of current astronomical foundation models.

\end{abstract}


\section{Introduction}

Quasar spectra carry information about accretion onto supermassive black holes and about the material along their lines of sight \citep{SHEN2013,MCQUINN2016}. Their continua and emission lines constrain the accretion flow, the broad-line region, and black hole masses \citep{SHAKURA1973,RICHARDS2006,DAVIS2011,VANDENBERK2001,PETERSON2004,VESTERGAARD2006}. Their absorption features trace quasar outflows, foreground gas, and the intergalactic medium, including the large-scale structure measured from the Ly$\alpha$ forest \citep{WEYMANN1991,MURRAY1995,RAUCH1998,BUSCA2013,DUMASDESBOURBOUX2020,DESI2025}.

Wide-area spectroscopic surveys extend these studies to larger and more varied samples \citep{YORK2000,DESI2016}. The DR16 quasar catalog of the Sloan Digital Sky Survey (SDSS) contains 750,414 quasars \citep{LYKE2020}. The Main Survey of Data Release 1 (DR1) of the Dark Energy Spectroscopic Instrument (DESI) includes about 1.55 million unique targets classified as quasars with reliable pipeline redshifts \citep{DESI2026}. Data sets of this size need methods that organize spectra by their spectral properties and support retrieval, population studies, and the identification of unusual objects \citep{YIP2004,TIWARI2025}.

Machine learning is an established tool for the analysis of quasar spectra. QuasarNET uses convolutional neural networks to classify sources and estimate redshifts \citep{BUSCA2018}. Dedicated classifiers identify broad absorption line (BAL) quasars from their \ion{C}{4} absorption regions \citep{GUO2019}. Supervised learning works well for such well-defined tasks. Its training objectives, however, are tied to particular labels. The performance must be reassessed when the target population, signal-to-noise ratio, or wavelength coverage changes. This motivates representations that can be reused and tested on several tasks and observing conditions.

Unsupervised and self-supervised methods can learn such representations. Principal component analysis (PCA) characterizes the diversity of quasar spectra \citep{YIP2004} and, combined with clustering, identifies spectroscopic anomalies \citep{TIWARI2025}. Quasar Factor Analysis combines latent factor modeling with intergalactic-medium priors to recover quasar continua and identify unusual spectra \citep{SUN2023}. SpenderQ learns compact, redshift-invariant encodings \citep{HAHN2025}, and QUEST uses a variational autoencoder to generate quasar spectra \citep{GUARNERI2026}. Beyond quasars, AstroCLIP and self-supervised spectral tokenizers apply learned representations to several downstream tasks \citep{PARKER2024,SHEN2025}.

A useful representation must retain spectral information despite heterogeneous noise, incomplete wavelength coverage, and spurious flux excursions \citep{DESI2026}. Reconstruction-based and generative approaches address these effects through noise modeling, masking, or training-sample selection \citep{SUN2023,GUARNERI2026}. Contrastive learning instead encourages agreement between perturbed views of the same spectrum, without pixel-by-pixel reconstruction \citep{CHEN2020}.

Here, we present the REstframe SPECtral Transformer (RESPECT), an encoder trained with a contrastive objective on 1,443,974 quasar spectra from DESI DR1. The encoder sees only the flux. It reads a spectrum as a sequence of short segments called tokens, places each token at its rest-frame wavelength, and learns from augmentations designed for quasar spectra. It compresses each spectrum into a vector of 128 numbers, which we call its embedding. Our central question is whether a single pretrained encoder can support tasks with different label requirements.

We test this question in three settings. Without labels or with only a few examples, we use the embedding to retrieve Type~II quasars and to detect outliers at fixed redshift (Section~\ref{sec:results_similarity}). With few labels, we classify BAL quasars, first on the catalog label and then on visually inspected spectra (Section~\ref{sec:results_bal}). Without any labeled errors, we predict the errors of the catalog redshifts from the response of the embedding to known redshift shifts (Section~\ref{sec:results_zoffset}). We then examine which parts of a spectrum the encoder attends to and discuss the limits of the model (Section~\ref{sec:discussion}). We release the resulting BAL class probabilities and redshift offsets. The code is available at \url{https://github.com/AnningGao/RESPECT}, and all the released data are available at \url{https://doi.org/10.5281/zenodo.24665392}.

\section{Data}
\label{sec:data}

\subsection{DESI Spectra}
\label{sec:data_desi}

\begin{figure*}[tp]
\centering
\includegraphics[width=\textwidth]{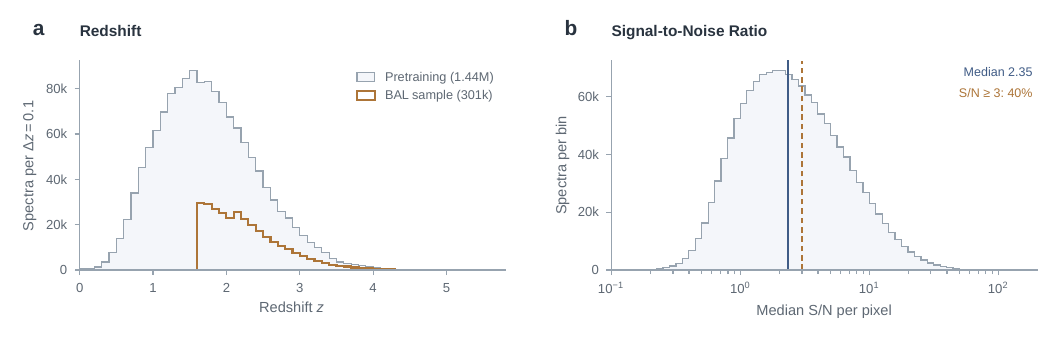}
\caption{Samples used in this paper. \textbf{(a)} Redshift distributions of the pretraining sample (filled) and the BAL sample (line). \textbf{(b)} Distribution of the median per-pixel SNR in the pretraining sample. The solid line marks the median, and the dashed line marks $\mathrm{SNR}=3$.}
\label{fig:catalog}
\end{figure*}

We draw the pretraining sample from the DESI DR1 main-survey dark-time quasar catalog and keep only objects originally selected as quasar targets \citep{DESI2025,DESI2026}. The sample contains 1,443,974 spectra at $0.05<z<5.73$ (Figure~\ref{fig:catalog}a). We measure the quality of each spectrum by its signal-to-noise ratio (SNR), the median over valid pixels of the flux divided by its uncertainty from the DESI pipeline \citep{GUY2023}. The sample has a median SNR of 2.35, and only 40\% of the spectra have $\mathrm{SNR}\geq3$ (Figure~\ref{fig:catalog}b). We apply no SNR threshold for pretraining, so the encoder sees the full range of noise levels in the survey.

Each spectrum also needs a redshift, because the encoder places every token at its rest-frame wavelength. We adopt the redshifts of the DESI DR1 quasar catalog prepared for the Ly$\alpha$ forest analyses, which come from Redrock, the template-fitting redshift code of DESI \citep{GUY2023,ANAND2024,BAULT2025,DESI2025}. These catalog redshifts can contain systematic errors, which we estimate in Section~\ref{sec:results_zoffset}.

\subsection{Broad Absorption Line Catalog}
\label{sec:data_bal}

The \ion{C}{4} BAL catalog of DESI DR1 provides the reference labels for our BAL classification \citep{DESI2025,MARTINI2025}. Its large, homogeneous sample lets us vary the training-set size systematically. The measurements come from the BAL finder in the public \texttt{baltools} package \citep{GUO2019,FILBERT2024,MARTINI2025}. For every quasar in its redshift range, the BAL finder fits the \ion{C}{4} region with quasar templates \citep{BRODZELLER2022}. The ratio of the observed flux to this fit is the normalized flux $f(v)$, where $v$ is the velocity blueward of the \ion{C}{4} line center. The balnicity index \citep[BI;][]{WEYMANN1991} and the absorption index \citep[AI;][]{HALL2002} then quantify the absorption troughs. In the DESI implementation they are
\begin{equation}
\begin{aligned}
\mathrm{BI}&=-\int_{25000}^{3000}\left[1-\frac{f(v)}{0.9}\right]C(v)\,dv,\\
\mathrm{AI}&=-\int_{25000}^{0}\left[1-\frac{f(v)}{0.9}\right]C(v)\,dv,
\end{aligned}
\label{eq:bi_ai}
\end{equation}
with $v$ in km~s$^{-1}$. Here $C(v)=1$ inside a trough, a contiguous region where $f(v)<0.9$, once the trough extends over more than 2000~km~s$^{-1}$ for BI or 450~km~s$^{-1}$ for AI, and $C(v)=0$ elsewhere. The DESI implementation also treats AI and BI troughs differently in three further ways.\footnote{The three differences can be found in the \texttt{baltools} repository, \url{https://github.com/paulmartini/baltools}. Because of them, AI is zero for 33 of the 20,950 spectra with $\mathrm{BI}>0$ in the BAL sample defined below. In 18 of the 33, which include spectrum \#1 of Figure~\ref{fig:bal}d, one invalid pixel inside the trough makes the trough fail the significance test of the AI search.} In rare cases, AI is therefore smaller than BI, or zero when BI is non-zero.

BI counts only broad troughs at least 3000~km~s$^{-1}$ from the line center, the classical definition of a BAL quasar. AI also counts narrower troughs and absorption that extends to zero velocity \citep[see also][]{FILBERT2024}. In tests on mock spectra, $\mathrm{AI}>0$ has a purity of about 90\% and an expected completeness of about 53\% for the SNR distribution of the DR1 quasars \citep{MARTINI2025}.

For the downstream analysis, we select the 300,728 quasars at $1.6\leq z<5$ with $\mathrm{SNR}\geq3$ and without a redshift warning from the pipeline (Figure~\ref{fig:catalog}a). We call them the BAL sample. The redshift cut keeps the whole rest-frame window 1400--1600~\AA, which the classifier uses, within the observed range. The SNR cut keeps the spectra for which the completeness of the BAL finder exceeds about 85\% in the mock tests \citep{MARTINI2025}. In the BAL sample, 28.1\% of the quasars have $\mathrm{AI}>0$ and 7.0\% have $\mathrm{BI}>0$. These values are higher than the values in \cite{MARTINI2025} simply because of the SNR cut.

\section{Model Implementation}
\label{sec:method}

\begin{figure*}[tp]
\centering
\includegraphics[width=\textwidth]{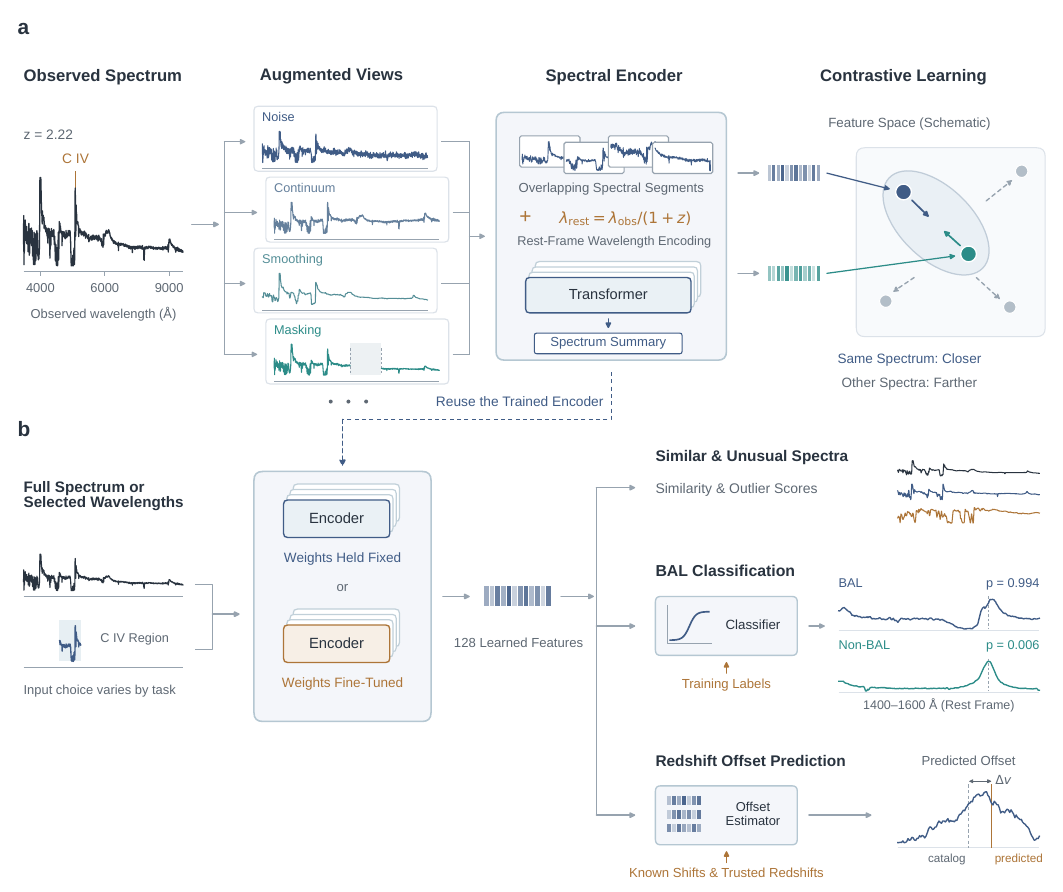}
\caption{RESPECT overview. \textbf{(a)} Pretraining. Each observed spectrum is perturbed into several augmented views (Table~\ref{tab:augmentations} lists all transformations). A shared Transformer encoder reads overlapping spectral segments, each with a rest-frame wavelength encoding, and summarizes every view as a 128-dimensional embedding. Contrastive learning brings views of the same spectrum closer together than views of other spectra. \textbf{(b)} Downstream applications. The trained encoder, with its weights held fixed or fine-tuned, reads the whole spectrum or selected rest-frame windows. Its embedding is used for similarity search and outlier detection (top, Section~\ref{sec:results_similarity}), for BAL classification (middle, Section~\ref{sec:results_bal}), and for redshift-offset prediction (bottom, Section~\ref{sec:results_zoffset}). }
\label{fig:method_overview}
\end{figure*}

RESPECT learns a reusable representation of quasar spectra without labels for any downstream task (Figure~\ref{fig:method_overview}). It has two parts. A Transformer encoder turns each spectrum into a 128-dimensional embedding. A contrastive objective trains the encoder to give similar embeddings to perturbed views of the same spectrum.

\subsection{Model Architecture}
\label{sec:architecture}

RESPECT uses a Transformer encoder \citep[][hereafter \citetalias{VASWANI2017}]{VASWANI2017}. Its only input is the coadded flux, without normalization, in the flux units of the DESI pipeline. The inverse variance is used only for the SNR and for the noise augmentation. Table~\ref{tab:settings} lists the settings of the encoder and of its training.

A Transformer operates on a sequence of tokens. Here, a token represents a short segment of the spectrum. We group neighboring pixels into $N$ overlapping patches of 23 pixels each. A shared linear projection maps the flux values in each patch to a token, a vector of 128 numbers. The patches shorten the sequence, which reduces the cost of self-attention. Their overlap lets a feature near a patch boundary appear in the neighboring token as well.

We define the patches on a logarithmic wavelength grid, on which a feature of fixed velocity width occupies the same number of tokens at every redshift. We therefore interpolate the flux linearly onto a shared observed-frame grid that is uniform in $\log\lambda$. The grid keeps the endpoints and the number of pixels of the native DESI grid, which gives 38.7~km~s$^{-1}$ per pixel.

Some pixels are invalid, because of cosmic rays, detector defects, or low flat-field response \citep{GUY2023}. Others we mask on purpose, in the augmentations or to restrict the input to selected wavelengths. Every token that contains such a pixel is dropped from the attention computation, so it does not contribute to the update of any other token.

The flux projection does not tell the encoder where a token lies in wavelength. We therefore add the sinusoidal positional encoding of \citetalias{VASWANI2017} to each flux token. In place of the integer token index, the position $p_j$ of token $j$ is its rescaled logarithmic rest-frame wavelength,
\begin{equation}
\begin{aligned}
p_j &= \frac{\ln\lambda_{{\rm rest},j} - \ln\lambda_{\rm min}}{\Delta} + 1,\\
\Delta &= \frac{\ln\lambda_{\rm max} - \ln\lambda_{\rm min}}{N}.
\end{aligned}
\label{eq:pe_position}
\end{equation}
Here $\lambda_{{\rm rest},j}=\lambda_{{\rm obs},j}/(1+z)$ is the rest-frame wavelength of the central pixel of token $j$, and $z$ is the redshift given to the encoder. It is the catalog redshift, written $Z$ in Section~\ref{sec:results_zoffset}, except for the trial redshifts of that section. The limits $\lambda_{\rm min}$ and $\lambda_{\rm max}$ bound the rest-frame wavelengths covered by the full training sample. A transition observed at different redshifts then has a common wavelength reference, although the accessible rest-frame range still changes with redshift.

\begin{table}[tp]
\centering
\caption{Settings of the encoder and of the contrastive pretraining.}
\label{tab:settings}
\small
\setlength{\tabcolsep}{4pt}
\renewcommand{\arraystretch}{1.08}
\begin{tabular}{ll}
\hline
Setting & Value \\
\hline
Observed grid & 3600--9824~\AA, uniform in $\log\lambda$ \\
Grid pixels & 7,781 \\
Pixel spacing & $\Delta\log_{10}\lambda=5.604\times10^{-5}$ \\
Patch size & 23 pixels \\
Patch overlap & eight pixels on each side \\
Number of patches $N$ & 512 \\
Limits $\lambda_{\rm min}$, $\lambda_{\rm max}$ & $\approx$532~\AA, $\approx$9345~\AA \\
Embedding dimension & 128 \\
Encoder layers & 4 \\
Attention heads per layer & 8 \\
Feed-forward dimension & 512 \\
Dropout rate & 0.1 \\
Views of each spectrum & 3 \\
Batch on each GPU & 192 spectra, $M=576$ views \\
GPUs & four NVIDIA H100 \\
Temperature $\tau$ & 0.1 \\
Initial learning rate & $10^{-4}$ \\
Weight decay & $10^{-2}$ \\
Training epochs & 50 \\
\hline
\end{tabular}
\end{table}

We prepend one more token, the learnable CLS (classification) token, to the spectral tokens. It carries no flux and receives no wavelength encoding. Through four encoder layers, it gathers information from all spectral tokens. The layers follow \citetalias{VASWANI2017}, with residual connections and layer normalization \citep{BA2016}. The final CLS token is the embedding of the spectrum, $\mathbf{h}_i=f_\theta(\mathbf{x}_i,z_i)$.

\subsection{Contrastive Pretraining}
\label{sec:training}

For each spectrum, we construct three views, namely two independently augmented views and the original, unaugmented spectrum. Views of the same spectrum are positive pairs, and views of other spectra form the comparison population. The training signal comes from the identity of the spectrum and not from a class label or a fitted physical parameter. We use a multi-positive contrastive loss based on the framework of \citet{CHEN2020}. The loss over the $M$ views of a batch is
\begin{equation}
    \mathcal{L}_{\rm con}
    =-\frac{1}{M}\sum_{a=1}^{M}
    \log\frac{\sum_{p\in P(a)}\exp(s_{ap}/\tau)}
    {\sum_{b\ne a}\exp(s_{ab}/\tau)},
    \label{eq:contrastive_loss}
\end{equation}
where $P(a)$ is the set of the other views of the same spectrum as view $a$, and $\tau$ is the temperature. The loss is small when each view is more similar to the other views of its own spectrum than to the views of other spectra. The similarity $s_{ab}$ is the cosine similarity between the projected vectors $\mathbf{q}_a$ and $\mathbf{q}_b$ of views $a$ and $b$, with $\mathbf{q}_a=g(\mathbf{h}_a)$. Here $\mathbf{h}_a$ is the CLS embedding of view $a$, and $g$ is a projection head, a two-layer multilayer perceptron (MLP) with batch normalization \citep{IOFFE2015}. Following \citet{CHEN2020}, we compute the loss on $\mathbf{q}$ and not on $\mathbf{h}$, so that the embedding itself keeps more information. The projection head $g$ is used only during training, and all downstream analyses use $\mathbf{h}$.

The augmentations fall into three groups (Table~\ref{tab:augmentations}). Added noise, median filtering, and continuum perturbation vary the observational appearance without a change of the wavelength coverage. Wavelength masking varies the coverage, while emission-line protection keeps selected identifying features. Edge trimming and phase padding reduce shortcuts through which the window boundaries or the token-grid alignment reveal the redshift.

\begin{table*}
\centering
\caption{Definitions, parameters, and intended roles of the spectral augmentations.}
\label{tab:augmentations}
\small
\renewcommand{\arraystretch}{1.18}
\begin{tabular}{lll}
\hline
Operation & Transformation & Intended role \\
\hline
\tcell{0.18\textwidth}{Added noise} & \tcell{0.46\textwidth}{Add Gaussian noise with a common standard deviation $\sigma_{\rm add}$ to every pixel, with $\sigma_{\rm add}$ drawn uniformly between 0 and the value that would lower the SNR of the spectrum to 3. With a probability of 0.1, no noise is added.} & \tcell{0.27\textwidth}{Make the embedding insensitive to the noise realization and to SNR.} \\
\tcell{0.18\textwidth}{Median filtering} & \tcell{0.46\textwidth}{Replace the flux of the augmented views by its running median over $k$ pixels, with $k=1$, 3, 5, or 7 drawn with probabilities of 0.5, 0.25, 0.15, and 0.1, once for each batch. The value $k=1$ leaves the views unchanged.} & \tcell{0.27\textwidth}{Reduce sensitivity to isolated flux excursions and to small-scale fluctuations, including the pixel-scale texture of the noise.} \\
\tcell{0.18\textwidth}{Continuum perturbation} & \tcell{0.46\textwidth}{Multiply the flux by a power law $A(\lambda/\lambda_{\min})^\alpha$, with $\alpha\sim U[-1,1]$ and $A$ drawn uniformly from the range that keeps the multiplier within $[0.5, 2]$ over the full wavelength range.} & \tcell{0.27\textwidth}{Make the embedding insensitive to the overall flux scale and continuum slope.} \\
\tcell{0.18\textwidth}{Wavelength masking} & \tcell{0.46\textwidth}{With a probability of 0.1, the view is left unmasked. Otherwise, a fraction $f=0.9u^8$ of the pixels, with $u\sim U(0,1)$ and a mean of 0.1, is divided among $B$ contiguous blocks, with $B$ drawn uniformly from $\{1,\dots,5\}$. The blocks are placed at random positions and may overlap. Patches containing masked pixels are excluded from attention.} & \tcell{0.27\textwidth}{Force the encoder to recognize an object from partial wavelength coverage, using several redundant features. This mimics how redshift moves different parts of the rest-frame spectrum into or out of the observed window.} \\
\tcell{0.18\textwidth}{Emission-line protection} & \tcell{0.46\textwidth}{With a probability of 0.5, $n$ lines are selected at random from those of Ly$\alpha$, \ion{N}{5}, \ion{Si}{4}, \ion{C}{4}, \ion{C}{3}], \ion{Mg}{2}, H$\beta$, and H$\alpha$ that fall within the observed range, with $n$ drawn uniformly from 1 to the number of such lines. Pixels within $\pm3000$~km~s$^{-1}$ of each selected line are kept unmasked, even if they fall inside a masking block.} & \tcell{0.27\textwidth}{Keep physically identifying features in both views, so that heavy masking does not leave two views of the same spectrum with nothing in common.} \\
\tcell{0.18\textwidth}{Edge trimming} & \tcell{0.46\textwidth}{Invalidate the first $t_{\rm b}$ and the last $t_{\rm r}$ valid pixels of each augmented view, with $t_{\rm b}$ and $t_{\rm r}$ drawn independently and uniformly from $\{0,\dots,255\}$, i.e., up to 0.0143~dex. Trimmed pixels are treated as masked.} & \tcell{0.27\textwidth}{Blur the redshift information carried by the rest-frame wavelengths of the window edges, by up to $\Delta z\approx0.1$ at $z=2$.} \\
\tcell{0.18\textwidth}{Phase padding} & \tcell{0.46\textwidth}{Extend the logarithmic grid by 46 invalid pixels on the blue side (0.0026~dex, about three patch strides) and shift each view, including the unaugmented one, by an independent random offset of $k\in\{0,\dots,46\}$ pixels. The redshift used in the wavelength encoding is replaced by $z_{\rm eff}$, with $1+z_{\rm eff}=(1+z)\,10^{(k-46)\,\Delta\log_{10}\lambda}$, so that every pixel keeps its true rest-frame wavelength. After training, embeddings are computed with $k=46$.} & \tcell{0.27\textwidth}{Randomize the alignment between the spectrum and the token lattice, whose phase would otherwise encode $z$.} \\
\hline
\end{tabular}
\vspace{3pt}
\parbox{0.95\textwidth}{\footnotesize
The listed roles are intended training constraints, and individual operations need not modify every view. The operations are applied in the order listed. All except phase padding act only on the augmented views, and the unaugmented view receives phase padding only.
}
\end{table*}

We minimize Equation~\eqref{eq:contrastive_loss} with the AdamW optimizer \citep{LOSHCHILOV2019} and a cosine-annealing schedule \citep{LOSHCHILOV2017}. The loss is evaluated separately on each of four GPUs, and the gradients are averaged.

\label{sec:downstream}

For all downstream applications (Figure~\ref{fig:method_overview}b), the pretrained encoder is held fixed unless stated otherwise. We compute a whole-spectrum embedding or a restricted-wavelength embedding, for which we mask the pixels outside selected rest-frame windows. Because the encoder meets such gaps during pretraining, no retraining is necessary. The whole-spectrum embedding is used for the similarity search, the outlier detection, and the attention analysis. The BAL classification uses the rest-frame 1400--1600~\AA\ \ion{C}{4} region. The redshift calibration and the Type~II ranking use windows of $\pm10{,}000$~km~s$^{-1}$ around 20 broad and narrow emission lines (Appendix~\ref{app:zoffset_narrow}). We call this the emission-line embedding.

\begin{figure*}[tp]
\centering
\includegraphics[width=\textwidth]{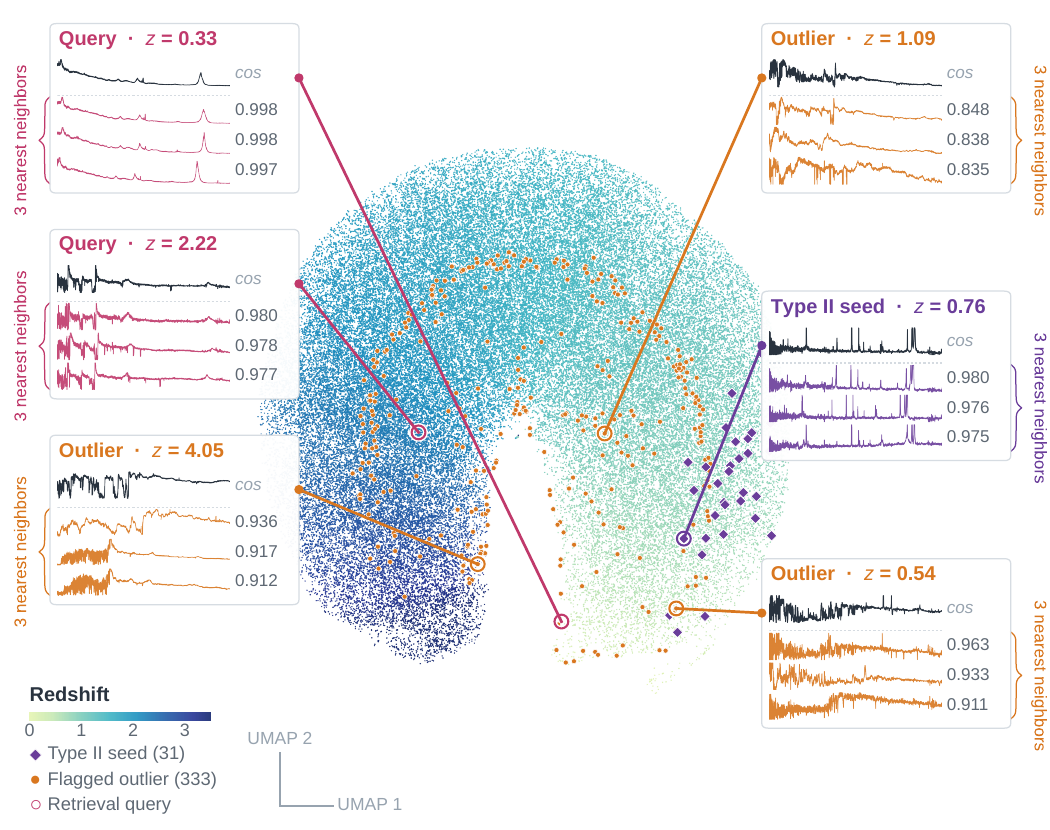}
\caption{UMAP projection of the whole-spectrum embeddings for a random subsample of 80,000 objects, colored by redshift. Orange points mark the 333 outliers from the SNR $>5$ pool, and purple diamonds mark the 31 Type~II quasar seeds. Each card shows a query spectrum (dark) and its three nearest neighbors, with their cosine similarities in the 128-dimensional embedding. Spectra are shown in the observed frame.}
\label{fig:umap_retrieval}
\end{figure*}

\section{Spectral Similarity and Outlier Detection}
\label{sec:results_similarity}

We first ask whether local neighborhoods in the RESPECT embedding have an astrophysical meaning. The contrastive objective never labels two different quasars as similar, so any such structure is an emergent property of the encoder. If it exists, the same embedding can retrieve analogues of a known object and identify spectra with few close counterparts.

\label{sec:retrieval}

Figure~\ref{fig:umap_retrieval} shows a two-dimensional Uniform Manifold Approximation and Projection \citep[UMAP;][]{MCINNES2018} of the whole-spectrum embeddings. We use it only for visualization and rank all neighbors by cosine similarity in the original 128-dimensional space. Redshift dominates the structure. The embeddings form a continuous arch along which redshift varies smoothly. In a random subsample of spectra with SNR $\geq3$, 66\% of the nearest neighbors lie within $|\Delta z|/(1+z)<0.01$ of their query, compared with 2\% for random pairs. Much of this order is expected, because the rest-frame range of a spectrum, and hence its set of emission lines, changes with redshift, but part of it comes from the observed-frame noise pattern of the data (Section~\ref{sec:caveats}).

The cards in Figure~\ref{fig:umap_retrieval} show the local structure. Each card pairs a query spectrum with its three nearest neighbors. Among the spectra with SNR $>5$, the median similarity of a spectrum to its nearest neighbor is 0.985. The neighbors of the two ordinary quasars are typical in this respect and reproduce both the emission-line profiles and the continuum shape of the query. The neighbors of the three outliers, selected below, are less similar, as the values on the cards show, and share only some features of the query. Common quasars therefore lie in dense regions of the embedding with close spectral analogues, whereas unusual spectra have few convincing counterparts.

We next test the neighborhoods on a rare and faint population. Our reference objects, which we call seeds, are 31 visually confirmed Type~II quasars at $0.36<z<1.13$ from the DESI secondary target program for dust-reddened quasars \citep{FAWCETT2023}. In these quasars the broad-line region is obscured, which leaves narrow emission lines without broad permitted lines \citep{ZAKAMSKA2003,REYES2008}. The seeds have a median SNR of 2.0. The seed at $z=0.76$ in Figure~\ref{fig:umap_retrieval} retrieves neighbors that share its narrow [\ion{O}{2}], H$\beta$, and [\ion{O}{3}] lines.

Because these lines define the population, we rank the full sample in the emission-line embedding. We apply no SNR cut, because it would remove most of the seeds. Because a close match to a single noisy seed can occur by chance, we rank each object by a score $S$, its mean cosine similarity to the five seeds that it resembles most.

Similarity in the embedding does not by itself make an object a Type~II quasar. We test the ranking against a Type~II selection from emission-line fits, which is independent of the embedding. Appendix~\ref{app:typeii} describes the seeds and this selection and shows the ten highest-ranked candidates. Of the non-seed objects with line fits, 7.2\% pass this selection. A ranking without information about Type~II spectra would give this fraction at every depth of the ranked list. Instead, all ten of the highest-ranked objects pass, as do 76\% of the top 100, 61\% of the top 1,000, and 41\% of the top 10,000. No line measurement enters the ranking, so this agreement demonstrates rare-spectrum retrieval. It is not a confirmed Type~II catalog, because expert inspection has validated neither the ranking nor the line selection.

\label{sec:outliers}

To find unusual spectra without examples, we look for outliers in the embedding at fixed redshift. We search the 332,009 spectra with SNR $>5$, because lower-SNR spectra would otherwise dominate the ranking. We divide the sample into bins of redshift and compute the Mahalanobis distance \citep{MAHALANOBIS1936} of each embedding from the embeddings in its bin. This distance measures how far a spectrum lies from the typical spectrum at its redshift, in units of the scatter at that redshift. The 0.1\% of the spectra with the largest distances are the 333 outliers (Appendix~\ref{app:outliers}).

The 333 outliers are spread over the full redshift range (Figure~\ref{fig:umap_retrieval}). The inspected candidates include heavily reddened quasars, low-ionization BAL quasars, including those with iron absorption (FeLoBALs), galaxy-dominated spectra, stars, incorrect catalog redshifts, and data artifacts. In a blind visual inspection, 248 of the 333 outliers (74\%) are judged unusual, compared with 6\% of 666 control spectra matched in redshift and SNR (Appendix~\ref{app:outliers}). The main residual bias is data quality. Of the 333 outliers, 80 lie in the highest-SNR 1\% of their redshift bin, about 24 times the number expected by chance. About one third of the inspected objects in this group look ordinary. The embedding therefore retains information about the noise level, even after noise augmentation.

\section{BAL Classification}
\label{sec:results_bal}

The searches above need no training. We now turn to a task that needs labels and ask how few are enough. BAL quasars trace quasar outflows through their broad, blueshifted \ion{C}{4} troughs \citep{WEYMANN1991,MURRAY1995}, and their identification matters for outflow studies and for Ly$\alpha$ forest analyses \citep{DESI2025}. The DESI catalog labels give a uniform benchmark to measure label efficiency against classifiers trained from scratch, with randomly initialized weights and no pretraining \citep{GUO2019}. Labels derived from absorption indices, however, do not capture all trough morphologies \citep{MARTINI2025}. We therefore also use visually inspected spectra to define a three-class classification of \ion{C}{4} absorption.

\subsection{Label Efficiency of the Pretrained Encoder}
\label{sec:bal_efficiency}

We use $\mathrm{AI}>0$ as the catalog label to reproduce, and not as a physical definition of BAL quasars. We split the 300,728 spectra by \texttt{TARGETID} into 210,508 for training and 45,110 each for validation and testing.

We compare four classifiers. Three of them place the same MLP head on the encoder and differ only in the treatment of the encoder. The encoder keeps its pretrained weights (frozen embedding), starts from them and is updated together with the head (fine-tuning), or starts from random weights (training from scratch). The fourth is a logistic regression on 20 PCA components \citep{YIP2004}. All methods use the rest-frame 1400--1600~\AA\ \ion{C}{4} region, except in the whole-spectrum rows of Table~\ref{tab:bal_ablation}. We vary the number of labels from 32 to the full training set, with the same subsets and five random seeds for each method. Label counts include the subset reserved for model selection (Appendix~\ref{app:bal_training}).

We score each classifier on the test set by the area under the receiver operating characteristic curve (ROC AUC), which is 0.5 for random guesses and 1 for perfect separation.

\begin{figure*}[t]
\centering
\includegraphics[width=\textwidth]{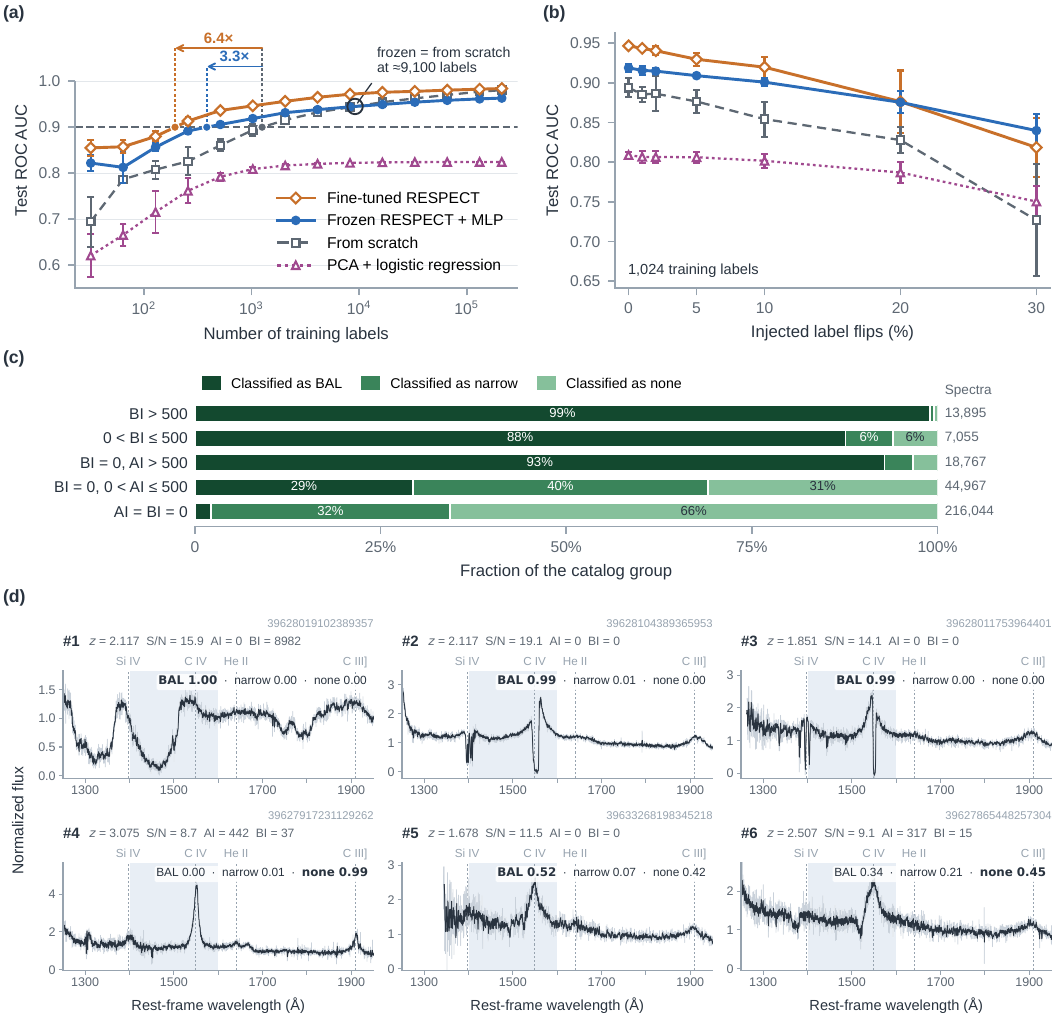}
\caption{BAL classification. \textbf{(a)} Test ROC AUC against the number of training labels for the four classifiers of Section~\ref{sec:bal_efficiency}, all with the \ion{C}{4}-region input. Points are means over five random seeds, and error bars are standard deviations. Vertical lines rise from where each curve first reaches a ROC AUC of 0.90 (dashed line), and the arrows give the label savings relative to training from scratch. The circle marks where the frozen and from-scratch curves cross. \textbf{(b)} Test ROC AUC against the fraction of inverted training labels, with 1,024 labels, scored against the unaltered catalog labels, with symbols as in (a). \textbf{(c)} Classes assigned by the classifier of Section~\ref{sec:bal_vi} within groups of the catalog AI and BI (km~s$^{-1}$), for all 300,728 spectra. \textbf{(d)} Disagreements between the classifier and the catalog, among spectra with SNR $\geq8$ not used for training. Spectrum \#1 has BI $>0$ but AI $=0$, \#2 and \#3 are confident \vic{BAL} classifications with AI $=$ BI $=0$, \#4 is a catalog BAL classified as \vic{none}, and \#5 and \#6 are uncertain cases. Spectra are shown in the rest frame, raw (light) and smoothed (dark). The shaded band marks the classifier input, and the label at the upper right gives the three class probabilities. }
\label{fig:bal}
\end{figure*}

\begin{table*}[t]
\centering
\caption{BAL classification for each training method and input. Test ROC AUC and balanced F1 are the means over five random seeds (three for the fine-tuned encoder with the whole-spectrum input), with standard deviations of at most 0.024. The balanced F1 is the F1 score of the BAL class with the test spectra weighted so that BAL and non-BAL spectra have equal total weight, which makes it independent of the BAL fraction of the test set. The number of labels includes the fifth held out for model selection. Bold values mark the best result in each row. The principal-component baseline is defined for the \ion{C}{4} region only.}
\label{tab:bal_ablation}
\small
\setlength{\tabcolsep}{4.5pt}
\renewcommand{\arraystretch}{1.12}
\begin{tabular}{llcccccccc}
\hline
 & & \multicolumn{2}{c}{Frozen + MLP} & \multicolumn{2}{c}{Fine-tuned} & \multicolumn{2}{c}{From scratch} & \multicolumn{2}{c}{PCA + logistic regression} \\
Labels & Input & ROC AUC & Bal.\ F1 & ROC AUC & Bal.\ F1 & ROC AUC & Bal.\ F1 & ROC AUC & Bal.\ F1 \\
\hline
1,024 & \ion{C}{4} region & 0.919 & 0.821 & \textbf{0.946} & \textbf{0.863} & 0.894 & 0.812 & 0.809 & 0.736 \\
8,192 & \ion{C}{4} region & 0.944 & 0.867 & \textbf{0.972} & \textbf{0.909} & 0.943 & 0.867 & 0.822 & 0.750 \\
210,508 & \ion{C}{4} region & 0.963 & 0.893 & \textbf{0.984} & \textbf{0.931} & 0.981 & 0.925 & 0.824 & 0.753 \\
1,024 & Whole spectrum & 0.891 & 0.804 & \textbf{0.941} & \textbf{0.861} & 0.829 & 0.731 & \nodata & \nodata \\
8,192 & Whole spectrum & 0.918 & 0.836 & \textbf{0.971} & \textbf{0.904} & 0.935 & 0.856 & \nodata & \nodata \\
210,508 & Whole spectrum & 0.947 & 0.871 & \textbf{0.986} & \textbf{0.937} & 0.983 & 0.928 & \nodata & \nodata \\
\hline
\end{tabular}
\end{table*}

The main result is the reduction in required labels (Figure~\ref{fig:bal}a). A test ROC AUC of 0.90 requires about 190 labels for fine-tuning and 380 for the frozen embedding, compared with 1,250 from scratch. These are reductions by factors of 6.4 and 3.3. With only 32 labels, the frozen embedding reaches 0.822, compared with 0.695 from scratch.

Fine-tuning is the most accurate method at every label count. Training from scratch overtakes the frozen embedding only above about 9,100 labels. With the whole spectrum as input, fine-tuning is again the most accurate, but training from scratch overtakes the frozen embedding at fewer labels (Table~\ref{tab:bal_ablation}).

Pretraining also reduces the sensitivity to incorrect labels (Figure~\ref{fig:bal}b). With 1,024 labels of which 30\% are randomly inverted, the frozen embedding still reaches 0.840, compared with 0.818 for fine-tuning and 0.727 for training from scratch.

The catalog benchmark shows that a few hundred to a few thousand labels are sufficient to adapt RESPECT to \ion{C}{4} absorption. A classification defined directly from spectral morphology, by visual inspection, is therefore feasible.

\subsection{A Visually Defined Classification of \ion{C}{4} Absorption}
\label{sec:bal_vi}

We visually classify \ion{C}{4} absorption as \vic{BAL}, \vic{narrow}, or \vic{none}. The \vic{BAL} class requires a trough at least about 1,000~km~s$^{-1}$ wide in which the flux does not recover to the continuum. The \vic{narrow} class marks narrow absorption lines between which the flux recovers, and \vic{none} marks spectra without absorption beyond the noise. We inspect 1,450 spectra for training and 300 independent spectra for testing, and then fine-tune RESPECT with a three-class output. BAL troughs and narrow absorbers are a minority, so the inspected spectra are drawn in strata that over-sample them, and each spectrum is weighted by the size of its stratum divided by the number inspected from it (Appendix~\ref{app:vi}).

The classifier agrees with the visual class for 87.0\% of the test spectra, or 83.7\% with these weights. The agreement rises to 91.6\% for the 79\% of the test spectra whose margin is at least 0.5. The margin is the difference between the two highest class probabilities. Most disagreements occur between broad troughs and weak or blended narrow absorption. The addition of 5,948 further inspected spectra leaves the agreement unchanged within the uncertainties.

Applied to all 300,728 spectra, the classifier assigns 55,240 (18.4\%) to \vic{BAL}. This fraction agrees with the weighted \vic{BAL} fraction of 17.5\% in the inspected test set. The \vic{BAL} class is 2.6 times as large as the set of spectra with $\mathrm{BI}>0$. Most of the additional objects have $\mathrm{AI}>0$. They are troughs narrower than classical BALs (mini-BALs) or troughs near the \ion{C}{4} emission line, which BI excludes by construction. Another 4,673 have $\mathrm{AI}=\mathrm{BI}=0$. They include classical troughs missed by both indices and absorption outside the AI integration range (Figure~\ref{fig:bal}c,d).

Of the spectra with $\mathrm{BI}>0$, 1,017 are classified as \vic{narrow} or \vic{none}. Their median BI is only 114~km~s$^{-1}$, compared with 986~km~s$^{-1}$ for the full $\mathrm{BI}>0$ sample, and the confident cases generally show narrow absorption or no clear trough. The classifier does more than reproduce an AI or BI threshold. It applies the morphological definition of the visual classes across the survey.

We release all three class probabilities. Of the 55,240 objects assigned to \vic{BAL}, 2,554 have a BAL probability within 0.1 of the next class. Users can impose a probability or margin threshold to trade completeness for purity.

\section{Calibrating Quasar Redshifts}\label{sec:results_zoffset}

Our third application predicts a quantity for which no labels exist, namely the error of a catalog redshift. Several DESI science goals depend on accurate quasar redshifts. The redshifts set the line-of-sight positions of quasars for large-scale structure, define the rest frame for Ly$\alpha$ forest analyses, and give the systemic reference for line velocities \citep{DESI2016,BAULT2025,DESI2025}. They are difficult to calibrate, because the strongest emission lines are broad, asymmetric, and sometimes absorbed. The resulting errors are specific to each object and recur in every exposure. Repeat-observation tests of random precision therefore cannot detect them \citep{CHAUSSIDON2023}. RESPECT provides another signal. The encoder assigns each token a rest-frame wavelength from the supplied redshift. An incorrect redshift then displaces the whole emission-line pattern that the model sees. We ask whether this displacement can be recovered from the embedding.

We use all 581,890 spectra with SNR $\geq3$. Following \citet{CHAUSSIDON2023}, we express a redshift $z$ relative to the catalog value $Z$ as
\begin{equation}
    \Delta v=c\,\frac{z-Z}{1+\bar z},\qquad \bar z=\frac{z+Z}{2},
    \label{eq:dv}
\end{equation}
where positive $\Delta v$ means that the catalog redshift is too low.

\subsection{Method}
\label{sec:zoffset_method}

\begin{figure*}[tp]
\centering
\includegraphics[width=\textwidth]{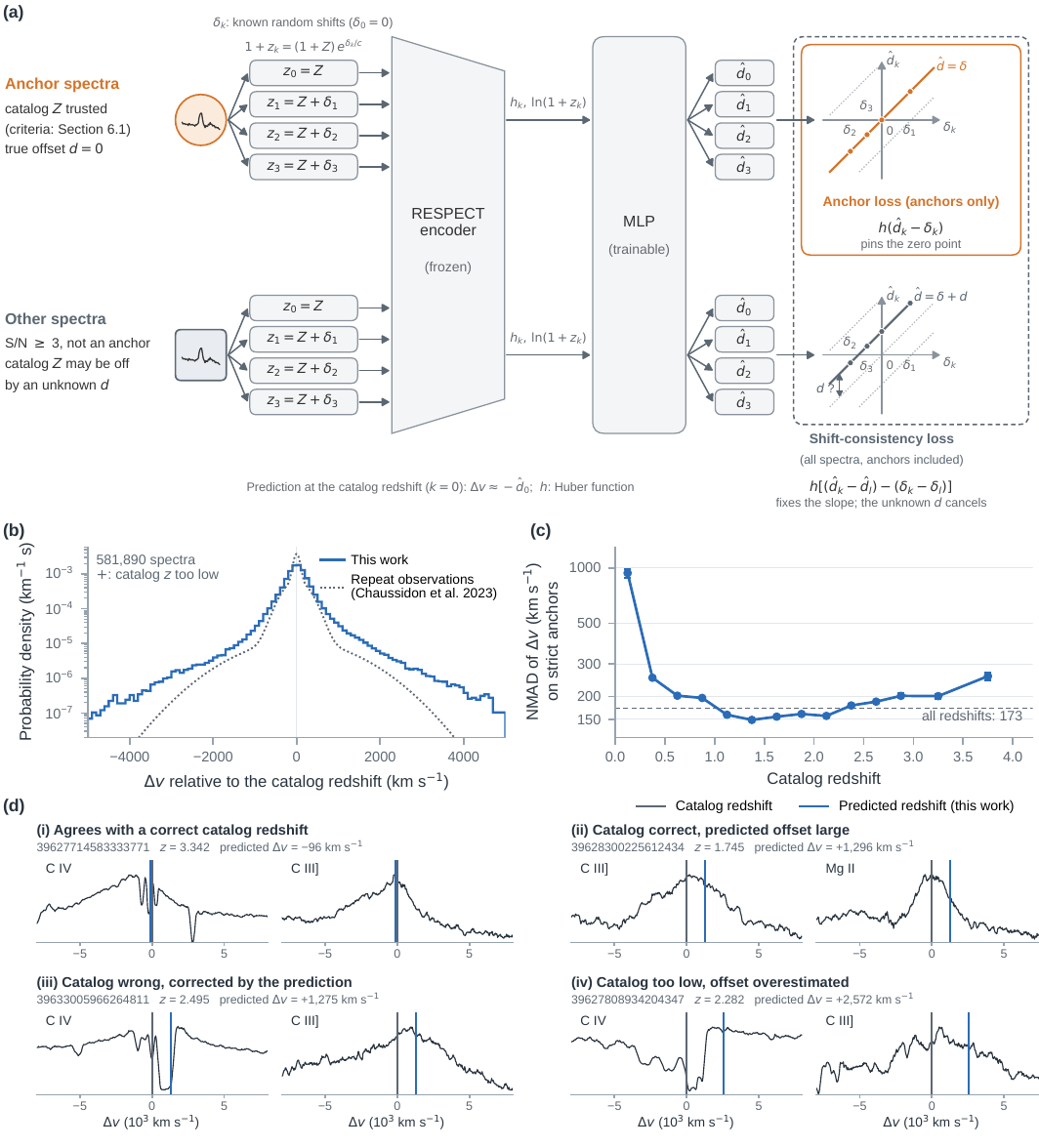}
\caption{Redshift-offset prediction. \textbf{(a)} Schematic of the estimator (Section~\ref{sec:zoffset_method}). \textbf{(b)} Distribution of the predicted offsets $\Delta v$ (Equation~\eqref{eq:dv}) of all spectra, with the repeat-observation error distribution of \citet{CHAUSSIDON2023}, its Gaussian widths divided by $\sqrt2$. \textbf{(c)} Scatter (normalized median absolute deviation, NMAD) of the predicted offsets of the strict anchors, which are clean spectra with trusted catalog redshifts (Section~\ref{sec:zoffset_method}), against redshift, with bootstrap errors, which are smaller than the markers in most bins. The dashed line marks the NMAD of all strict anchors combined, 173~km~s$^{-1}$. \textbf{(d)} One example of each of the four outcomes. Each example is shown in two windows around emission lines, in velocity relative to the catalog redshift (gray line), with our predicted redshift (blue line).}
\label{fig:zoffset}
\end{figure*}

We train a small network, the estimator, to predict the error of the catalog redshift of each spectrum from its emission-line embedding. The estimator learns from two sources. Artificial shifts teach how the embedding responds to a known redshift error. Spectra with trusted catalog redshifts, which we call anchors (selected below), set the zero point. Random errors in the anchor redshifts add scatter but average out over many anchors. Errors that depend on the spectrum would instead bias the zero point, and the anchor selection excludes them.

For each spectrum, we compute the emission-line embedding at the catalog redshift and at three trial redshifts $z'$, with $1+z'=(1+Z)\,e^{\delta/c}$, where $\delta_{i0}=0$ and the other shifts are drawn either from a Gaussian with a standard deviation of 1,000~km~s$^{-1}$ or uniformly within $\pm5{,}000$~km~s$^{-1}$. If the catalog redshift has an unknown error $d_i$, the error at a trial redshift is $d_i+\delta_{ik}$, with $d\approx-\Delta v$. The estimator, a two-layer MLP, takes the embedding and $\ln(1+z')$ and predicts $\hat d$.

Two loss terms train the estimator. Both use the Huber function $h$ \citep{HUBER1964}, which is quadratic for small residuals and linear for large ones, so a few large errors do not dominate. Shift consistency requires two predictions for the same spectrum to differ by the known imposed shift,
\begin{equation}
    \mathcal{L}_{\rm cons}=\underset{i,\,k<l}{\rm mean}\;h\!\left[(\hat d_{ik}-\hat d_{il})-(\delta_{ik}-\delta_{il})\right].
    \label{eq:lcons}
\end{equation}
The unknown $d_i$ cancels from this difference. The anchor loss then sets the zero point,
\begin{equation}
    \mathcal{L}_{\rm anchor}=\frac{\sum_i w_i\sum_{k=0}^{3}h(\hat d_{ik}-\delta_{ik})}{4\sum_i w_i}.
    \label{eq:lanchor}
\end{equation}
Here $w_i$ is the weight of spectrum $i$, which is nonzero only for anchors. The weights are fixed before training. For an anchor, $w_i$ is the fraction of all spectra divided by the fraction of anchors in its redshift bin of width 0.05, limited to the range 0.2--5 and scaled to a mean of 1 over the anchors. Every spectrum constrains the response to a shift, but only anchors constrain the zero point. The total loss is $\mathcal{L}_{\rm anchor}+\mathcal{L}_{\rm cons}$ (Figure~\ref{fig:zoffset}a). If every catalog redshift were an anchor, the estimator would learn to reproduce the failures that the calibration is intended to find.

We first select 176,309 strict anchors. They have SNR $\geq5$, agreement among the catalog, Redrock, and QuasarNET redshifts, and no BAL, damped Ly$\alpha$ system (DLA), narrow absorber, or bad pixel near an emission line \citep{WANG2022,HO2021,DESI2026}. With these strict anchors alone, no spectrum with such absorption would set the zero point, and the estimator could learn to associate absorption with a redshift error. We therefore add 112,372 contaminated spectra whose catalog redshifts are confirmed to within 500~km~s$^{-1}$ by fits to the more reliable \ion{C}{3}] and \ion{Mg}{2} lines. The resulting 288,681 anchors are weighted to match the redshift distribution of the full sample.

With five-fold cross-validation, every spectrum is predicted by an estimator that did not train on it. We measure the precision on the held-out strict anchors. This estimate includes the random error of their reference redshifts and applies directly only to clean spectra with SNR $\geq5$.

The residual bias and scatter depend on redshift and SNR. In each of 24 cells of redshift and SNR (Appendix~\ref{app:zoffset_narrow}), we measure the median $m_c$ and the scatter $\sigma_c$ of the predictions $\hat d_{i0}$ for the held-out strict anchors. The calibrated catalog offset is $\Delta v_i\approx-(\hat d_{i0}-m_c)$, and its empirical uncertainty is $\sigma_c=150$--891~km~s$^{-1}$. We flag spectra with both $|\Delta v_i|\geq1{,}000$~km~s$^{-1}$ and $|\Delta v_i|\geq3\sigma_c$. As an independent test, we determine the redshifts of 2,603 spectra by blind visual inspection. None of these determinations enters training or calibration. The 2,603 spectra consist of 1,403 flagged spectra drawn at random in five redshift ranges (Appendix~\ref{app:zoffset_narrow}), 900 unflagged spectra from strata in which real offsets are most likely to be missed, and 300 strict anchors that measure the errors of the inspection. The inspector determines each redshift without knowledge of the catalog redshift or of the prediction. On the 300 strict anchors, the inspected redshifts have a scatter of 206~km~s$^{-1}$.

\subsection{Results}
\label{sec:zoffset_results}

On the held-out strict anchors, the calibrated offsets have a scatter of 173~km~s$^{-1}$ (Figure~\ref{fig:zoffset}c). We measure the scatter as the normalized median absolute deviation (NMAD). It is lowest, about 150~km~s$^{-1}$, at $z\approx1$--2. It rises toward both ends of the redshift range and reaches nearly 1,000~km~s$^{-1}$ below $z\approx0.25$. The likely reason for this last rise is that \ion{Mg}{2} leaves the spectrum below $z\approx0.29$. The remaining broad Balmer lines are weak in many of these host-dominated spectra. The reference redshifts, in contrast, come from narrow lines, which the estimator does not follow. Only 0.5\% of the strict anchors are flagged. Of all 581,890 spectra, the method flags 18,457 (3.2\%), of which 14,234 are at $z\geq1.5$.

The flags are most reliable at high redshift. At $z\geq1.5$, blind inspection confirms 71\% of them and judges only 1\%--3\% to be unambiguously false. These flags recover 73\% of all inspected offsets above 1,000~km~s$^{-1}$. From the flagged and the unflagged spectra of this inspection, we estimate that 4.2\% of the 332,019 spectra at $z\geq1.5$ have catalog redshifts that are wrong by more than 1,000~km~s$^{-1}$. For comparison, the visual inspection of DESI survey-validation spectra found such errors for 4.5\% of the quasars at $z<2.1$ and for 12.2\% at $z>2.1$ \citep{ALEXANDER2023}. Below $z=1.5$, the flags are less reliable, and blind inspection confirms 45\% of them at $z=1$--1.5 and only 4\% at $z=0.3$--1. Most of these flags are not catalog errors. The estimator follows the broad lines, so a large prediction at low redshift usually measures a physical shift of the broad lines relative to the narrow-line frame (Appendix~\ref{app:zoffset_narrow}).

The estimator also overpredicts the magnitude of large offsets. For confirmed flags at $z\geq1.5$, the inspected offset is 84\%--88\% of the prediction. Part, but not all, of this bias is expected. The flagged spectra are selected on their predicted offsets, which favors predictions that scatter to larger magnitudes. The addition of visually determined redshifts to the anchors reduces the bias but increases the scatter. The overprediction therefore remains in the released offsets.

The predicted offsets of all spectra have a scatter of 226~km~s$^{-1}$ (Figure~\ref{fig:zoffset}b). The random-error distribution that \citet{CHAUSSIDON2023} infer from repeat observations has a scatter of 116~km~s$^{-1}$ and lighter tails. The excess includes systematic catalog errors shared by all exposures, estimator error, and the overprediction above. Figure~\ref{fig:zoffset}d shows representative successes and failures, and Appendix~\ref{app:zoffset_narrow} shows more.

The method does not require the full set of 288,681 anchors. We retrain the estimator on random subsets of the anchors, so their reliability does not change with their number, and always measure the scatter on the held-out strict anchors. At $z\geq1.5$, its scatter falls from 298~km~s$^{-1}$ with 100 anchors to 167~km~s$^{-1}$ with 10,000. This value is within 3\% of the scatter obtained with the full set. About $10^4$ trusted redshifts are thus sufficient to transfer this calibration strategy to a new sample.

We release $\Delta v$, its uncertainty $\sigma_c$, the predicted redshift, and the flag for the 581,890 spectra with $\mathrm{SNR}\geq3$ and without a redshift warning from the pipeline, in the same data release as the class probabilities of Section~\ref{sec:bal_vi}. Users can apply their own thresholds on $|\Delta v|$ and $|\Delta v|/\sigma_c$, and users who search for catalog errors can restrict the flags to $z\geq1.5$, where they are most reliable.

\section{Discussion}\label{sec:discussion}

\subsection{What the Encoder Attends To}
\label{sec:attention}

\begin{figure*}[tp]
\centering
\includegraphics[width=\textwidth]{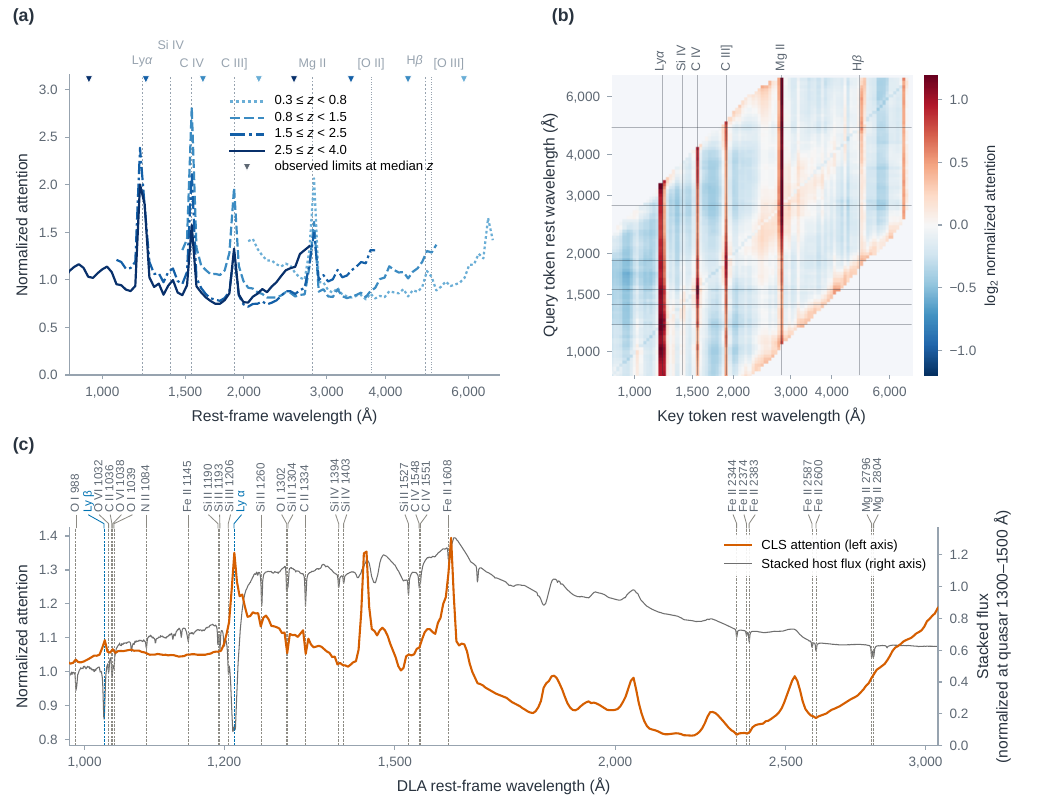}
\caption{Attention rollout of the encoder. \textbf{(a)} Attention from the CLS token to the spectral tokens against rest wavelength, stacked over 2,000 spectra in each of four redshift intervals. Triangles at the top mark the observed limits, 3600 and 9824~\AA, at the median redshift of each interval. \textbf{(b)} Attention among the spectral tokens, pooled over the 8,000 spectra of panel (a). Each row is a token that attends (query) and each column a token that is attended to (key), both at their rest wavelengths. Blank cells lie at wavelength separations that few or no spectra span. The color shows the base-2 logarithm of the normalized attention. In (a) and (b), lines mark prominent broad emission lines, and in (a), dotted lines mark the narrow [\ion{O}{2}] and [\ion{O}{3}] lines. \textbf{(c)} Attention from the CLS token (left axis) and the mean spectrum (right axis), stacked in the rest frame of 42,892 DLAs. Dashed lines mark the Ly$\alpha$ and Ly$\beta$ lines (blue) and the metal transitions (gray) of the absorbers. In all panels, a normalized attention of 1 corresponds to uniform attention over the valid tokens of a spectrum.}
\label{fig:attention}
\end{figure*}

The downstream tasks show what the embedding can do, but not which parts of a spectrum it is built from. We examine this with attention rollout \citep{ABNAR2020}, which combines the attention scores of all four layers of the encoder. It shows how much of the final content of the CLS token traces back to each input token. We normalize the attention of each spectrum so that a value of 1 means uniform attention over its valid tokens. We then stack 2,000 randomly chosen spectra in each of four redshift intervals on a common rest-frame wavelength grid.

The attention from the CLS token to the spectral tokens peaks at the broad emission lines \ion{C}{4}, \ion{C}{3}], \ion{Mg}{2}, and H$\beta$, and at the blend of Ly$\alpha$ with \ion{N}{5} (Figure~\ref{fig:attention}a). The peaks stay at the same rest wavelengths in every redshift interval, although the observed wavelength range moves across the rest frame. The encoder therefore reads the same physical features at every redshift. The emission-line protection (Table~\ref{tab:augmentations}) includes all of these lines and keeps a random selection of them unmasked in half of the augmented views. This may strengthen the attention to them. The attention among the spectral tokens shows the same preference. All tokens attend to the same few tokens on the emission lines, so the token-to-token matrix consists of vertical stripes (Figure~\ref{fig:attention}b).

The attention also rises toward both ends of the observed wavelength range, 3600 and 9824~\AA, although these ends are not spectral features. We interpret this rise as a response to noise. The noise of DESI spectra rises toward both ends as well, because of the residuals of the bright OH sky lines in the red \citep{GUY2023} and the low throughput of the instrument in the blue \citep{DESI2016B}. In agreement with this interpretation, pixels with extreme uncertainties at the bright sky lines dominate the outlier ranking unless they are masked (Appendix~\ref{app:outliers}).

The encoder attends to broad features and neglects narrow ones. The narrow [\ion{O}{2}] and [\ion{O}{3}] lines, common in the spectra of low-redshift quasars, produce no peak of their own in Figure~\ref{fig:attention}a, unlike the broad H$\beta$ line. Absorption gives the same result. We express the CLS attention in the rest frame of 42,892 DLAs and stack it together with the spectra (Figure~\ref{fig:attention}c). The DLAs come from the DESI DR1 DLA catalog \citep{WANG2022,HO2021,DESI2026}, with $\log N_{\rm H\,I}\geq20.3$ and a detection confidence above 0.9. The stacked spectrum shows both the broad damped Ly$\alpha$ trough and the narrow metal absorption lines of the absorbers. The attention peaks at the broad trough but shows no feature at any of the narrow metal lines. Its other peaks are the broad emission lines of the quasars, which are smeared but do not vanish in this frame.

\subsection{Limitations}
\label{sec:caveats}

The applications above also expose limitations. Some are specific to RESPECT, and some, we argue, are shared by most current foundation models of astronomical spectra.

\paragraph{The embedding carries no uncertainty.} Regression of the physical properties of galaxies and stars is one of the most common applications of foundation models in astronomy \citep{PARKER2024,PARKER2025,LEUNG2024,KOBLISCHKE2024,ZHAO2025}. We do not attempt such a regression here, for example of black hole masses, because the encoder is not a probabilistic model. Its embeddings carry no intrinsic uncertainty. Any error bar must come from the downstream model and be calibrated empirically on held-out data, as we do for the redshift offsets. The uncertainties that other models predict \citep{LEUNG2024,KOBLISCHKE2024,PARKER2025,ZHAO2025} are learned from the training labels and are not propagated from the flux uncertainties of each spectrum.

\paragraph{Only the most prominent features are learned.} The neglect of narrow features, and with it of the Ly$\alpha$ forest and of narrow metal absorption, is largely specific to quasar spectra. Models of stellar spectra are trained on spectra whose information lies mostly in narrow absorption lines \citep{KOBLISCHKE2024}, often after continuum normalization \citep{ZHAO2025}. Quasar spectra vary much more in their broad features, and these dominate the contrastive objective. A reconstruction term in the loss is a possible remedy.

\paragraph{The embedding dimensions have no individual physical meaning.} The information is spread over all 128 dimensions, and no single dimension corresponds to a physical quantity. Even the weaker goal of independence between groups of dimensions comes at a cost. In an earlier version of the model, a penalty on the distance correlation \citep{SZEKELY2007} between eight groups of dimensions lowered the BAL ROC AUC of the frozen embedding by 0.03--0.06.

\paragraph{The embedding retains observational properties of the data.} Noise augmentation does not remove the dependence on SNR, as the outlier ranking and the neighbors of the Type~II seeds show. The dependence on redshift is stronger, and nearest neighbors share redshift more than spectral shape. The cause lies in the observed frame. The pixel uncertainty rises at the blue end, at the joins between the spectrograph cameras, and at sky lines, so the noise of the flux carries a pattern whose rest wavelength depends on redshift. An earlier version of the model that also received the uncertainty of each pixel learned the redshift directly from it, which is why the final encoder sees only the flux. The recipe adopted here, with edge trimming and phase padding against this effect, lowers the fraction of nearest neighbors within $|\Delta z|/(1+z)<0.01$ from 91\% for our earlier training recipe to 66\%. Restricted-wavelength embeddings also reduce the effect, as in the BAL classification and the Type~II search.

\section{Conclusion}
\label{sec:conclusion}

We presented RESPECT, a Transformer encoder trained with a contrastive objective on 1,443,974 quasar spectra from DESI DR1. Our central question was whether a single pretrained encoder can support tasks with different label requirements. It can, with the following results.

\begin{enumerate}
\item \emph{The embedding groups similar spectra and supports searches for rare objects from a few examples.} We rank the spectra by their cosine similarity in the embedding to 31 visually confirmed Type~II quasars, with no classifier trained. Of the 1,000 highest-ranked spectra with line fits, 61\% pass an independent line selection, compared with 7.2\% of all spectra with line fits.

\item \emph{Outlier detection at fixed redshift finds physically unusual spectra without any examples.} The outliers include reddened and low-ionization BAL quasars, non-quasar spectra, incorrect catalog redshifts, and data artifacts, so the same scores can help to purify the catalog.

\item \emph{Pretraining makes BAL classification label-efficient, so visual inspection can replace an automated catalog label.} For a test ROC AUC of 0.90 on the catalog label, pretraining reduces the required labels by a factor of 6.4 with fine-tuning and 3.3 with the frozen embedding. Training from scratch overtakes the frozen embedding only above about 9,100 labels. Fine-tuned on 1,450 visually inspected spectra, the encoder agrees with the visual class for 87\% of the independently inspected test spectra. It classifies 18.4\% of the BAL sample as BAL quasars, between the 7.0\% with BI $>0$ and the 28.1\% with AI $>0$.

\item \emph{The response of the embedding to the supplied redshift reveals catalog redshift errors that repeat observations cannot detect.} An estimator trained only on known redshift shifts and on trusted redshifts predicts the redshift offsets of all 581,890 spectra with SNR $\geq3$. Its scatter is 173~km~s$^{-1}$ on the strict anchors. At $z\geq1.5$, blind visual inspection confirms 71\% of the flagged offsets. Below $z\approx1.5$, most flags come from shifts of the broad lines and not from catalog errors.

\item \emph{The encoder attends to broad spectral features and neglects narrow ones.} Its embedding carries no intrinsic uncertainty and retains the SNR and the observed-frame noise pattern of the data, which makes it cluster by redshift. The next generation of such models needs to solve these three problems.
\end{enumerate}

The human input for these applications is small. The BAL classes needed 1,450 visually inspected training spectra, and about $10^4$ trusted redshifts are sufficient for the redshift calibration. For DESI and for future spectroscopic surveys, an encoder that is pretrained once on unlabeled spectra is therefore a practical way to organize, classify, and check quasar samples.

\begin{acknowledgments}

We thank Paul Martini for detailed comments on the manuscript. We thank Victoria Fawcett for generously sharing her Type II QSO catalog. We are grateful to Shengyu He for insightful discussions of redshift failures in DESI and to Ben Wang for helpful discussions of Type II QSO selection. We also thank Xiaojing Lin for discussions of little red dots, whose apparent rarity in the local Universe motivated the initial development of RESPECT.

YST is grateful for the support of an Alexander von Humboldt Fellowship held at the Max Planck Institute for Astronomy.

This research used data obtained with the Dark Energy Spectroscopic Instrument (DESI). DESI construction and operations is managed by the Lawrence Berkeley National Laboratory. This material is based upon work supported by the U.S. Department of Energy, Office of Science, Office of High-Energy Physics, under Contract No. DE-AC02-05CH11231, and by the National Energy Research Scientific Computing Center, a DOE Office of Science User Facility under the same contract. Additional support for DESI was provided by the U.S. National Science Foundation (NSF), Division of Astronomical Sciences under Contract No. AST-0950945 to the NSF's National Optical-Infrared Astronomy Research Laboratory; the Science and Technology Facilities Council of the United Kingdom; the Gordon and Betty Moore Foundation; the Heising-Simons Foundation; the French Alternative Energies and Atomic Energy Commission (CEA); the National Council of Humanities, Science and Technology of Mexico (CONAHCYT); the Ministry of Science and Innovation of Spain (MICINN), and by the DESI Member Institutions: www.desi.lbl.gov/collaborating-institutions. The DESI collaboration is honored to be permitted to conduct scientific research on I'oligam Du'ag (Kitt Peak), a mountain with particular significance to the Tohono O'odham Nation. Any opinions, findings, and conclusions or recommendations expressed in this material are those of the author(s) and do not necessarily reflect the views of the U.S. National Science Foundation, the U.S. Department of Energy, or any of the listed funding agencies.

\end{acknowledgments}

\appendix

\section{The Type~II Seeds and the Line Selection}
\label{app:typeii}

The DESI secondary target program for dust-reddened quasars \citep{FAWCETT2023} targeted 3,038 objects with mid-infrared colors characteristic of active galactic nuclei (AGN) but optical colors outside the main DESI quasar selection. The program team visually inspected all 3,038 spectra and flagged 336 of them as Type~II quasars (V.~Fawcett, private communication). Of these 336, 31 are in our sample with a confident Type~II classification and a redshift $z<1.35$, the limit of the line fits below. The line fits agree with this classification. Twenty-seven of the 31 seeds show a detected [\ion{Ne}{5}]$\lambda3426$ line, whose 97~eV ionization potential requires an AGN continuum. Of the 29 with H$\beta$ in the spectral range, 28 have a single-Gaussian full width at half maximum (FWHM) below 2000~km~s$^{-1}$.

No Type~II classification exists for the DESI quasar sample as a whole. We therefore construct an independent reference from emission-line fits to the 431,490 objects at $z<1.35$. This limit keeps \ion{C}{4} out of the spectrum or at its blue edge, because broad absorption and blueshifts often complicate its profile. We fit each line window with a linear continuum plus zero, one, or two Gaussians per emission component, and the Bayesian information criterion (BIC) selects the model. A line counts as detected when it lowers the BIC by more than 10. Following the optical Type~II criteria of \citet{ZAKAMSKA2003}, \citet{REYES2008}, and \citet{YUAN2016}, we keep an object if it satisfies all three of the following criteria.
\begin{enumerate}
\item \textit{Evidence for an AGN.} The object shows at least one of a detected [\ion{Ne}{5}]$\lambda3426$ line, [\ion{O}{3}]$\lambda5007$ with FWHM $>400$~km~s$^{-1}$, $\log(\mathrm{[O\,III]/H\beta})>0.3$, a position above the maximum-starburst line of \citet{KEWLEY2001} in the [\ion{N}{2}] or [\ion{S}{2}] diagnostic diagram, or $\log(\mathrm{[Ne\,III]/[O\,II]})>-0.4$.
\item \textit{Luminosity.} $L_{[\mathrm{O\,III}]}>10^{8.3}\,L_\odot$ where [\ion{O}{3}] is detected, for the cosmology of \citet{PLANCK2020}. This criterion does not remove objects without detected [\ion{O}{3}].
\item \textit{No broad permitted lines.} No significant component broader than 2000~km~s$^{-1}$ in H$\beta$, H$\alpha$, or \ion{C}{3}], or broader than 3000~km~s$^{-1}$ in \ion{Mg}{2} when H$\beta$ is covered (2000~km~s$^{-1}$ otherwise). A component is significant if its flux exceeds three times its uncertainty and, when it is the broad part of a two-Gaussian fit, that fit improves the BIC by more than 30.
\end{enumerate}
These criteria leave 31,187 objects, which include 29 of the 31 seeds.

In the emission-line embedding, the ten nearest neighbors of each seed share the narrow [\ion{O}{2}]$\lambda3727$, [\ion{Ne}{3}]$\lambda3869$, and [\ion{O}{3}]$\lambda5007$ lines and the weak continuum of their seed. They also share its low SNR, with a median of 1.9, and 46\% of them lie within $|\Delta z|/(1+z)<0.01$ of their seed. Some neighbors, however, show broad \ion{Mg}{2} emission, the signature of a visible broad-line region, which the seeds lack. This is why we test the ranking against the line selection.

\begin{figure*}[tp]
\centering
\includegraphics[width=0.99\textwidth]{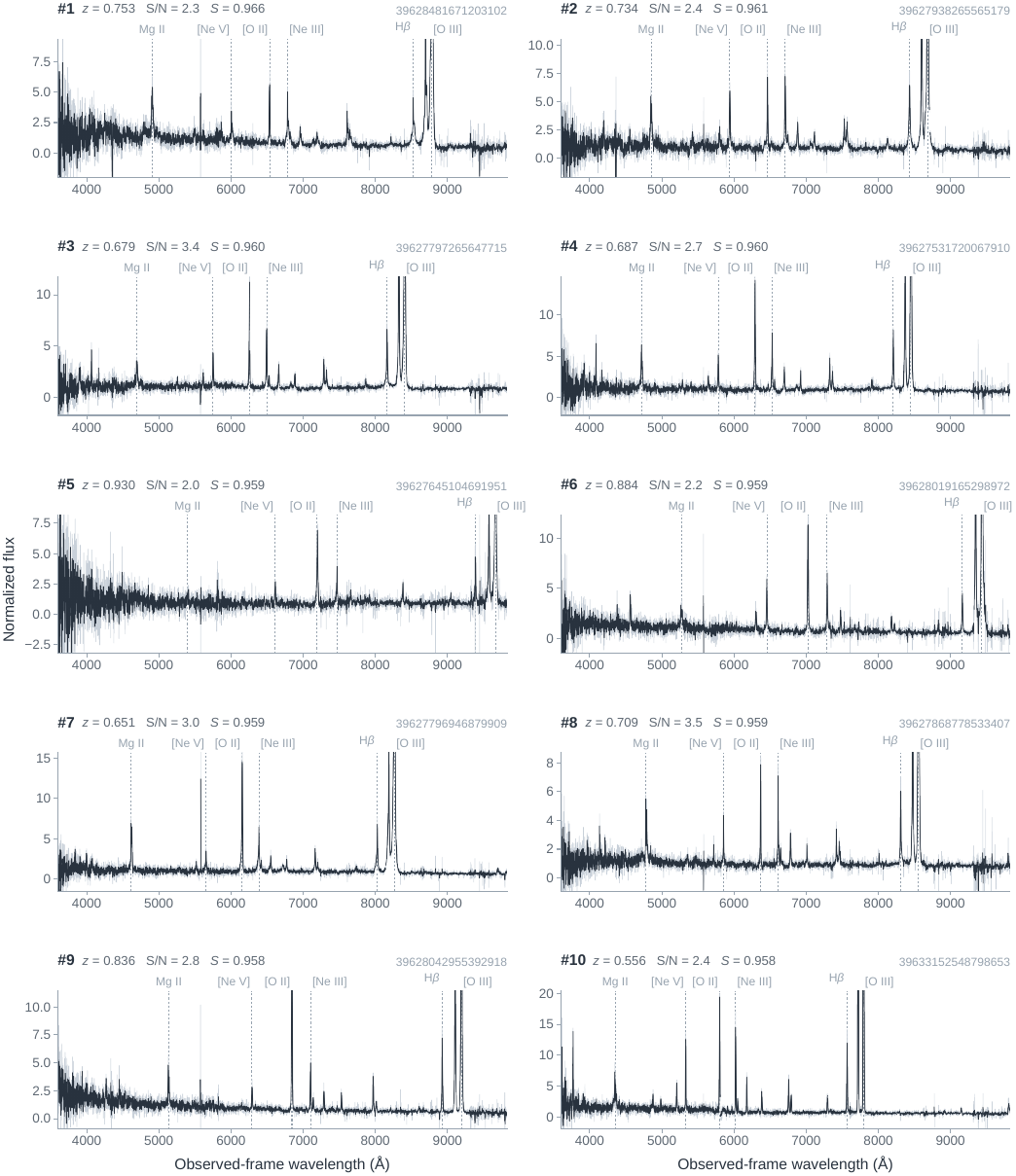}
\caption{The ten highest-ranked Type~II candidates in the emission-line embedding, with the seeds excluded. Each panel shows a spectrum in the observed frame, raw (light) and smoothed (dark). Invalid and masked pixels are not drawn, and long gaps are shaded. The header gives the rank, redshift, SNR, score $S$, and \texttt{TARGETID}. Dotted lines mark emission lines at their observed wavelengths.}
\label{fig:typeii_top10}
\end{figure*}

Figure~\ref{fig:typeii_top10} shows the ten highest-ranked candidates. All ten pass the line selection. Their spectra show narrow [\ion{O}{2}], [\ion{Ne}{3}], [\ion{Ne}{5}], H$\beta$, and [\ion{O}{3}] lines, the signatures used to identify the seeds.

\section{Outlier Detection}
\label{app:outliers}

Redshift dominates the structure of the embedding. Outlier detectors applied to the whole pool of spectra with SNR $>5$, such as an isolation forest, therefore mainly return spectra at $z<0.5$, which are unusual only in redshift. We instead score each spectrum against the spectra at the same redshift. Before scoring, we mask pixels whose uncertainty exceeds $10^3$ times the local median uncertainty. These pixels occur in 1.0\% of the spectra of the pool, mostly at the bright OH sky lines near 9,400~\AA. Their extreme flux values would otherwise dominate the outlier ranking.

We normalize the embeddings to unit length and whiten them. A principal component analysis of the pool keeps the 36 components that hold 99\% of the variance. The 128 dimensions are centered but not standardized before this analysis, and the analysis is unweighted, because the embedding carries no uncertainty (Section~\ref{sec:caveats}). Each component is scaled to unit variance, which gives a vector $\mathbf{u}_i$ for spectrum $i$. We then divide the pool into 40 redshift bins with equal numbers of spectra. In each bin $b$, we estimate the mean $\mathbf{m}_b$ and the covariance $\boldsymbol{\Sigma}_b$ of $\mathbf{u}$ with the shrinkage estimator of \citet{LEDOIT2004}, which keeps $\boldsymbol{\Sigma}_b^{-1}$ stable. The outlier score of a spectrum in bin $b$ is its squared Mahalanobis distance,
\begin{equation}
    D_i^2=(\mathbf{u}_i-\mathbf{m}_b)^{\top}\boldsymbol{\Sigma}_b^{-1}(\mathbf{u}_i-\mathbf{m}_b).
    \label{eq:zmaha}
\end{equation}
All bins share one ranking. The distribution of $D_i^2$ within each bin has heavier tails than the $\chi^2$ distribution expected for Gaussian vectors, so we use the score only to rank spectra. The selection is insensitive to the number of bins. With 20 or 80 bins, the outlier sets share 285 and 294 of their 333 spectra with the 40-bin set.

We test the outliers by blind visual inspection. The 333 outliers are mixed with 666 control spectra, two for each outlier, drawn from the non-outlier spectra closest to it in redshift and SNR. A spectrum is judged unusual if it shows a strong physical peculiarity, an incorrect catalog redshift, or a data artifact. Of the 333 outliers, 248 (74\%) are judged unusual, compared with 39 of the 666 controls (6\%). A second inspection, with the catalog entries visible, assigned a class to each peculiar outlier. After both inspections, the largest classes among the outliers are reddened quasars (111), BAL quasars (71), and incorrect catalog redshifts (26).

\begin{figure*}[tp]
\centering
\includegraphics[width=\textwidth]{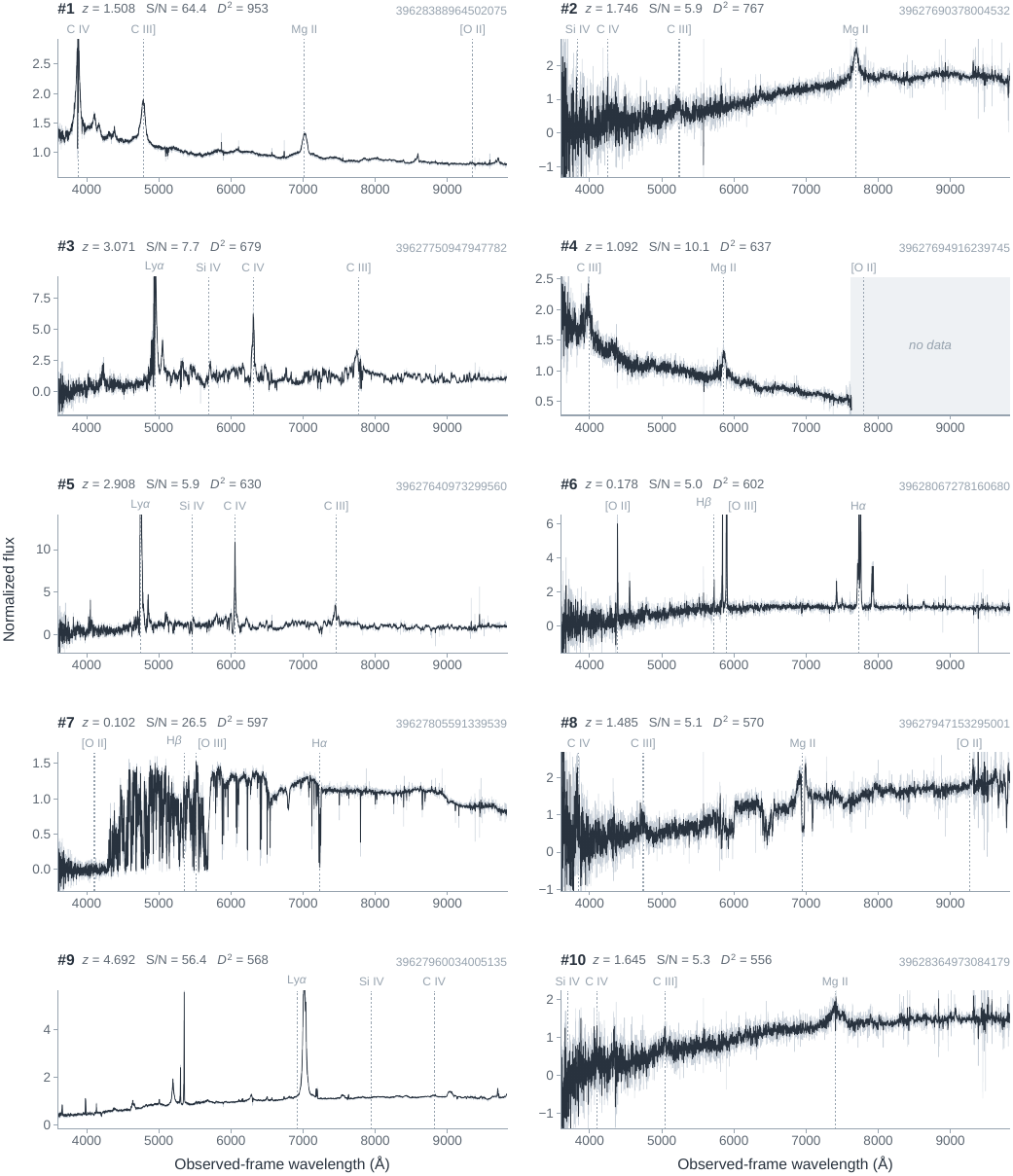}
\caption{The ten outliers with the largest scores $D^2$ (Equation~\eqref{eq:zmaha}) in the SNR $>5$ pool. The layout is as in Figure~\ref{fig:typeii_top10}, and the header gives the rank, redshift, SNR, $D^2$, and \texttt{TARGETID}. The shaded region in \#4 marks the absence of valid data redward of 7620~\AA.}
\label{fig:outliers_top10}
\end{figure*}

Figure~\ref{fig:outliers_top10} shows the ten highest-scoring outliers. Spectra \#2, \#8, and \#10 are heavily reddened quasars, whose continua rise toward longer wavelengths, and \#8 also shows strong absorption troughs blueward of \ion{Mg}{2}. Spectra \#3, \#5, and \#6 show only narrow emission lines. Spectra \#7 and \#9 have incorrect catalog redshifts, and \#4 is a data artifact with no valid pixels redward of about 7600~\AA. Spectrum \#1 looks like an ordinary quasar. It has the highest SNR in its redshift bin and illustrates the SNR bias of the detector.

\section{Training Settings of the BAL Classifiers}
\label{app:bal_training}

The three neural-network classifiers of Section~\ref{sec:bal_efficiency} use the same head, an MLP with hidden layers of 256 and 128 units, batch normalization, ReLU activations, and a dropout rate of 0.2. They also use the same class-weighted binary cross-entropy loss. For the frozen embedding, we train the head with AdamW \citep{LOSHCHILOV2019} at a constant learning rate of $10^{-3}$ and a weight decay of $10^{-4}$, for at most 200 epochs.

The fine-tuned and from-scratch models are trained with AdamW, batches of 64 spectra, and no augmentation. The weight decay of $10^{-2}$ is not applied to biases, normalization parameters, or the CLS token. The head uses a learning rate of $10^{-3}$, and the encoder $10^{-4}$ when fine-tuned and $10^{-3}$ when trained from scratch.

Training stops after 20 evaluations without improvement. With 256 labels or more, we keep the state with the lowest loss on the held-out fifth of the labels and choose the threshold that maximizes its balanced F1. With fewer labels, each model is trained for 2,000 steps, and we keep its final state with a threshold of 0.5. The PCA baseline uses the 400 pixels of the rest-frame \ion{C}{4} window, with each spectrum divided by its median, 20 principal components, and an $L_2$-regularized logistic regression with balanced class weights. In this PCA, the pixels are centered but not standardized, and their uncertainties are not used. The scores of the 20 components are standardized before the regression.

\section{Visual Inspection of \ion{C}{4} Absorption}
\label{app:vi}

We inspect each spectrum on a page that shows the whole spectrum and the \ion{C}{4} region in velocity, without catalog values. Each spectrum is assigned one of three classes.
\begin{enumerate}
\item \vic{BAL} spectra show a broad trough, roughly 1,000~km~s$^{-1}$ wide or wider, within which the flux does not recover to the continuum. Shallow but wide troughs count, as do blends of narrow lines that run together without recovery.
\item \vic{narrow} spectra show narrow absorption lines, typically \ion{C}{4} doublets a few hundred km~s$^{-1}$ wide, between which the flux recovers to the continuum.
\item \vic{none} spectra show no absorption beyond the noise.
\end{enumerate}
A spectrum with both a trough and narrow lines is classified as \vic{BAL}. Spectra that cannot be classified are not used. Two flags are recorded as well. The \vic{at/redward} flag marks absorption at or redward of the \ion{C}{4} line center, and the \vic{blend} flag marks a \vic{BAL} trough made of narrow lines that run together.

\begin{figure*}[t]
\centering
\includegraphics[width=\textwidth]{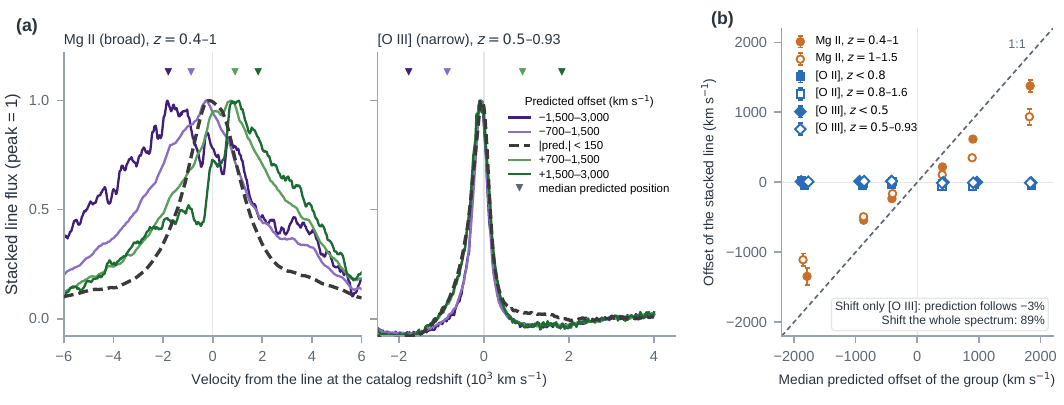}
\caption{The redshift-offset estimator follows the broad lines at low redshift. \textbf{(a)} Stacked profiles of the broad \ion{Mg}{2} line at $z=0.4$--1 (left) and the narrow [\ion{O}{3}]$\lambda5007$ line at $z=0.5$--0.93 (right), in the frame of the catalog redshift, for groups of spectra binned by their predicted offset (colors) and for strict anchors with predicted offsets below 150~km~s$^{-1}$ (dashed). Each stack is divided by a linear continuum and scaled to a peak of 1. Triangles mark where each line would lie if the catalog redshift were wrong by the median predicted offset of the group. \textbf{(b)} Offset of the stacked line, relative to the stack of strict anchors, against the median predicted offset of each group, for \ion{Mg}{2} (orange) and for [\ion{O}{2}] and [\ion{O}{3}] (blue) in several redshift ranges. A line that moves by the full predicted offset lies on the one-to-one relation (dashed), and a line that stays at the catalog redshift lies at zero. Error bars are bootstrap errors of the position of the stacked line. The text box gives the response of the prediction when only the [\ion{O}{3}] lines of 2,000 strict anchors are shifted, and when the whole spectrum is shifted relative to the redshift given to the encoder.}
\label{fig:zoffset_narrow}
\end{figure*}

\begin{figure*}[tp]
\centering
\includegraphics[width=\textwidth]{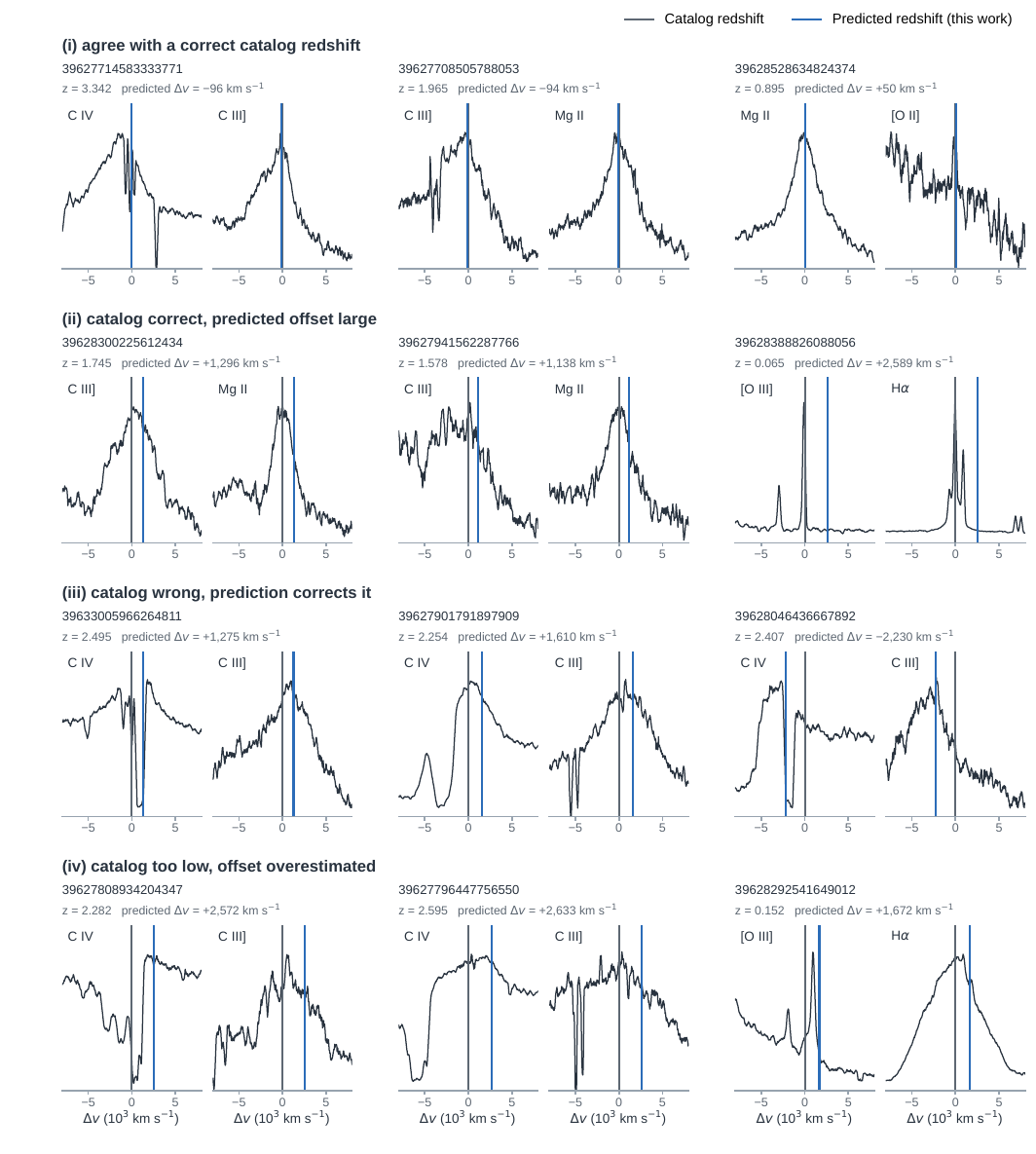}
\caption{Example spectra for the four outcomes of the redshift-offset prediction, namely (i) agreement with a correct catalog redshift, (ii) a correct catalog redshift with a large predicted offset, (iii) a wrong catalog redshift corrected by the prediction, and (iv) a catalog redshift that is too low, with an overestimated predicted offset. Each spectrum is shown in two windows around its main emission lines, in velocity relative to each line at the catalog redshift. Vertical lines mark the catalog redshift (gray, at zero) and our predicted redshift (blue). The header gives the \texttt{TARGETID}, the catalog redshift, and the predicted offset $\Delta v$ in km~s$^{-1}$. Three examples are shown for each outcome.}
\label{fig:zoffset_examples}
\end{figure*}

The inspected training spectra come from the training and validation sets of Section~\ref{sec:bal_efficiency}, and the inspected test spectra from its test set. The catalog BI and AI and the automated search for narrow dips are used only to select spectra and never as labels. Table~\ref{tab:vi_strata} gives the strata of 1,000 of the training spectra, and most of the other 450 come from similar strata. Of these 1,000 spectra, 390 are classified as \vic{BAL}, 365 as \vic{narrow}, and 245 as \vic{none}.

The stratum of narrow dips at or redward of the line center overlaps the two strata with $\mathrm{BI}=0$ and $\mathrm{AI}>0$. About 1.5\% of the spectra are counted in two strata, which we neglect. The 300 test spectra are a random 30\% of each stratum of a 1,000-spectrum sample drawn from the test set in the same strata. They are weighted in the same way and are never used for training or model selection.

\begin{table}[tp]
\centering
\caption{Strata of 1,000 of the inspected training spectra. The automated search looks for narrow dips in the smoothed \ion{C}{4} region and is used only to select spectra. AI and BI are in km~s$^{-1}$.}
\label{tab:vi_strata}
\small
\setlength{\tabcolsep}{3.5pt}
\renewcommand{\arraystretch}{1.12}
\begin{tabular}{lrr}
\hline
\tcell{0.52\columnwidth}{Catalog values and automated search} & Inspected & In the sample \\
\hline
\tcell{0.52\columnwidth}{$\mathrm{BI}>500$} & 100 & 11,716 \\
\tcell{0.52\columnwidth}{$0<\mathrm{BI}\leq500$} & 100 & 5,994 \\
\tcell{0.52\columnwidth}{$\mathrm{BI}=0$, $\mathrm{AI}>500$} & 150 & 15,845 \\
\tcell{0.52\columnwidth}{$\mathrm{BI}=0$, $0<\mathrm{AI}\leq500$} & 150 & 38,234 \\
\tcell{0.52\columnwidth}{$\mathrm{BI}=0$, narrow dips at or redward of the line center} & 100 & 19,079 \\
\tcell{0.52\columnwidth}{$\mathrm{AI}=0$, narrow dips, none at or redward} & 200 & 35,759 \\
\tcell{0.52\columnwidth}{$\mathrm{AI}=0$, no narrow dips} & 200 & 133,006 \\
\hline
\end{tabular}
\end{table}

To test whether more labels improve the classifier, we labeled 5,948 further spectra from the training and validation sets in three rounds of about 2,000. In each round, half of the spectra were those on which the previous classifier was least certain, a quarter those on which it confidently disagreed with a label based on the catalog and the automated search, and a quarter random.

The classifier is the pretrained encoder fine-tuned on the \ion{C}{4} region with the settings of Appendix~\ref{app:bal_training}. Its head is that of Section~\ref{sec:bal_efficiency}, widened to five outputs. A softmax over three of them gives the class probabilities, and a sigmoid of each of the other two gives the probability of a flag. The loss is the sum of a class-weighted cross-entropy for the class and of binary cross-entropies for the two flags. We average the probabilities of three models trained with different random seeds.

Of the 39 disagreements on the 300 test spectra, 16 are spectra inspected as \vic{narrow}, typically with weak lines, that the classifier assigns to \vic{none}. Another 9 are \vic{BAL} spectra with the \vic{blend} flag that it assigns to \vic{narrow}. The classifier agrees with the inspection on the \vic{at/redward} flag for 93\% of the test spectra, and on the \vic{blend} flag for 81\% of the spectra that both classify as \vic{BAL}. A classifier on the frozen embedding of the same encoder, trained on the same labels, agrees with the inspected class for 81.3\% of the test spectra. With the 5,948 additional labels, the fine-tuned classifier agrees for 85.0\%.

\section{Details of the Redshift Offsets}
\label{app:zoffset_narrow}

The emission-line embedding uses Ly$\alpha$, \ion{N}{5}, \ion{Si}{4}, \ion{C}{4}, \ion{He}{2}$\lambda1640$, \ion{C}{3}], \ion{Mg}{2}, [\ion{Ne}{5}]$\lambda\lambda3346,3426$, [\ion{O}{2}]$\lambda3727$, [\ion{Ne}{3}]$\lambda3869$, \ion{He}{2}$\lambda4686$, H$\beta$, [\ion{O}{3}]$\lambda\lambda4959,5007$, [\ion{N}{2}]$\lambda\lambda6548,6584$, H$\alpha$, and [\ion{S}{2}]$\lambda\lambda6717,6731$. The 24 calibration cells of Section~\ref{sec:zoffset_method} combine eight redshift ranges, with edges at $z=0.3$, 0.5, 1, 1.5, 2, 2.5, and 3, and three SNR ranges, with edges at 5 and 10. The flagged spectra of the visual inspection are drawn in the redshift ranges $z<0.3$, 0.3--1, 1--1.5, 1.5--2.5, and $z\geq2.5$.

Below $z\approx1.5$, Redrock can use \ion{Mg}{2} and narrow lines close to the systemic redshift, so large catalog errors are rare. The estimator, however, follows the broad lines. Their peaks can lie several hundred km~s$^{-1}$ from the systemic redshift, by a different amount in each quasar.

Figure~\ref{fig:zoffset_narrow} tests this with stacks of spectra grouped by their predicted offset. If a large predicted offset were a true error of the catalog redshift, every line would be displaced by that amount in the frame of the catalog redshift. All points in Figure~\ref{fig:zoffset_narrow}b would then lie on the one-to-one line. The narrow [\ion{O}{2}] and [\ion{O}{3}] lines are not displaced. They stay within about 60~km~s$^{-1}$ of the catalog redshift in every group, which gives the horizontal row of points in Figure~\ref{fig:zoffset_narrow}b. The catalog redshift therefore agrees with the narrow-line redshift, whatever the estimator predicts. The broad \ion{Mg}{2} line, in contrast, moves by 50\%--75\% of the predicted offset at $z=0.4$--1 and by 27\%--60\% at $z=1$--1.5. The predicted offset thus measures the displacement of the broad lines from the narrow-line frame.

In a controlled test, we shift only the [\ion{O}{3}] lines of 2,000 strict anchors by a few hundred km~s$^{-1}$, and the prediction moves by $-3\%$ of the shift. It follows 89\% of a shift of the whole spectrum relative to the supplied redshift. This agrees with the attention of the encoder, which neglects narrow features.

Above $z\approx1.6$, [\ion{O}{2}]$\lambda3727$ leaves the observed range, and no strong narrow lines remain. The catalog redshift and the estimator then both rely on the broad lines. A large predicted offset there indicates that an absorber, a BAL trough, or a blend pulled the catalog fit.

Figure~\ref{fig:zoffset_examples} shows three example spectra for each of the four outcomes of Figure~\ref{fig:zoffset}d, chosen among spectra with SNR $\geq10$ and judged by visual inspection. Outcome (ii) occurs for a BAL quasar, a quasar with an associated absorber on the \ion{C}{4} peak, and a host-dominated narrow-line spectrum. Outcome (iii) occurs for a quasar with associated absorbers on Ly$\alpha$, \ion{N}{5}, \ion{Si}{4}, and \ion{C}{4} and for two BAL quasars.

\bibliography{ref}
\bibliographystyle{aasjournalv7}

\end{document}